\documentclass[aps,prd,reprint,floatfix,superscriptaddress,nofootinbib]{revtex4-2}
\usepackage[utf8]{inputenc}
\usepackage[T1]{fontenc}
\usepackage{amsmath,amssymb,mathtools,bm}
\usepackage{graphicx}
\usepackage{microtype}
\usepackage{xcolor}
\usepackage{tikz}
\usetikzlibrary{positioning,arrows.meta,calc,fit,backgrounds}
\usepackage[hidelinks]{hyperref}
\graphicspath{{figures/}}
\newcommand{\ket}[1]{\left|#1\right\rangle}
\newcommand{\bra}[1]{\left\langle #1\right|}
\newcommand{\braket}[2]{\left\langle #1\middle|#2\right\rangle}
\newcommand{\vac}{\mathrm{vac}}
\newcommand{\ee}{e}
\newcommand{\ii}{i}
\newcommand{\dd}{\mathrm{d}}

\newcommand{\HOM}{\mathrm{HOM}}
\newcommand{\env}{\mathrm{env}}
\newcommand{\nn}{\mathrm{nn}}
\newcommand{\Earth}{\oplus}
\usepackage{comment}

\begin{document}
\title{Entanglement dynamics of quantum memory networks due to spacetime curvature}
\author{Mustafa Gündoğan}
\email{mustafa.guendogan@physik.hu-berlin.de}
\affiliation{Institut für Physik and Center for the Science of Materials Berlin (CSMB), Humboldt-Universität zu Berlin, 12489 Berlin, Germany}
\author{Marina Pisaturo}
\affiliation{Universität Bremen, Bibliothekstraße 1, 28359 Bremen, Germany}
\author{Dennis Rätzel}
\email{dennis.raetzel@zarm.uni-bremen.de}
\affiliation{ZARM, Universität Bremen, Am Fallturm 2, 28359 Bremen, Germany}
\date{\today}

\begin{abstract}
Quantum clock interferometry offers a means of exploring the interplay between quantum mechanics and general relativity. Here we show how an entangled network of spatially distributed quantum memories enables quantum interference to probe spacetime curvature. A single photon in a superposition of two frequencies is distributed among the memories and interferes after storage and retrieval. Three equally spaced memories resolve the second spatial difference of the gravitational redshift profile, giving access to a tidal component of spacetime curvature. We derive the interference probabilities, including the phases introduced by memory control fields. For a terrestrial array spanning one kilometre, we predict a curvature contribution to the relative envelope phase approaching $0.1$~rad after ten seconds of storage. A complementary protocol employing a three-photon W state encoded in frequency eliminates the common optical carrier while retaining curvature sensitivity. Our results open new possibilities for experimental investigations of quantum coherence and entanglement in curved spacetime.\end{abstract}

\maketitle
\raggedbottom

\section{Introduction}
\label{sec:introduction}

The interplay between quantum physics and general relativity is an active area of research, ranging from proposals to probe the quantum nature of gravity~\cite{Bose2017,Marletto2017,Carney2019} to studies of how coherent quantum systems evolve in curved spacetime~\cite{ZychBrukner2018,Zych2011,Zych2012}. Gravitational redshift provides a direct experimental connection between these subjects: clocks at different positions in a gravitational field accumulate different proper times over a common reference interval, as demonstrated by precision optical clock comparisons~\cite{Chou2010,McGrew2018,Ludlow2015,Mehlstaeubler2018,Bothwell2022,Zheng2023}. When a system carrying an internal clock follows a coherent superposition of paths, the accumulated proper times can also become correlated with its internal evolution. This correlation can make the paths distinguishable and reduce their interference visibility upon recombination~\cite{Zych2011,Pikovski2015,Pikovski2017}. Quantum clock interferometry explores these effects by combining coherent spatial superpositions with relativistic time dilation~\cite{Roura2020,Roura2021,Margalit2015,Loriani2019}. Atom interferometric proposals also examine redshift tests using internal transitions~\cite{DiPumpo2021,Ufrecht2020,DiPumpo2023}, while studies of quantum clock dynamics address time dilation in delocalized clocks, atomic spectra and extended light clocks~\cite{Smith2020,Khandelwal2020,Grochowski2021,Bravo2023,Sorci2026}.

For light, a coherent superposition of two frequencies can serve as a clock, with a relative phase evolving at the frequency splitting. Linear optics allows the spatial paths to be prepared and recombined independently, while quantum memories provide a way to extend the interaction time without increasing the optical path length. Long-distance coherence has been demonstrated in fibre interferometers, including a recent $50$~km experiment at the single photon level~\cite{Yu2026}. With quantum memories, the photon can instead be distributed among spatially separated nodes, mapped onto collective excitations and retrieved after a controlled storage interval. Coherent storage of photonic qubits, broadband photons and frequency-multiplexed states provides the relevant light--matter operations~\cite{Lvovsky2009,Hammerer2010,Heshami2016,Gundogan2015,Seri2019,England2015}. Building on studies of gravitational effects in two-photon interference~\cite{Barzel2022,Brady2021}, memory-assisted arrangements have been proposed in which differences in proper time accumulate during storage and are subsequently read out through interference~\cite{Barzel2024,Gundogan2026Clock}.

While gravitational redshift describes the difference in clock rates between two positions, its spatial variation also carries information about the tidal gravitational field and spacetime curvature. A fixed pair of memories provides one redshift comparison, whereas resolving this spatial variation requires comparing the phase differences accumulated over neighboring baselines. Three equally spaced memories provide two baselines of equal length at different positions, whose phase differences respond differently when the redshift gradient varies across the array. Their difference gives the second spatial finite difference of the redshift profile, which approaches a local tidal curvature component for a sufficiently short array in the appropriate static geometry. Quantum networks of entangled clocks have been proposed for precision frequency comparisons~\cite{Komar2014} and demonstrated with two remotely entangled optical ion clocks~\cite{Nichol2022}. Related proposals have considered curvature sensing with path-entangled light~\cite{Mieling2022}, distributed atomic clocks~\cite{Borregaard2025,Covey2025} and entangled quantum clocks~\cite{Djordjevic2026}. A light-pulse atom interferometer geometry that isolates the second derivative of the gravitational potential has also been proposed~\cite{Werner2025}. Here we investigate the effects of curvature in quantum memory networks, using interference in a balanced optical multiport to read out the phases accumulated during storage.

In this work, we extend memory-assisted quantum clock interferometry from two-arm arrangements~\cite{Barzel2024, Gundogan2026Clock} to balanced multiport beamsplitters with an arbitrary number of arms, identifying the tritter as the smallest fixed geometry that can resolve the quadratic variation of the redshift profile. Keeping the memory write, storage and readout operations explicit allows us to identify how the gravitational redshift enters the accumulated phases. The single photon readout retains an optical-frequency carrier, placing demanding requirements on phase stability. We therefore also consider a three-photon input with one photon in each arm, where interference between different frequency assignments cancels the common optical phase while preserving the dependence on the clock-frequency splitting. Finally, we evaluate the curvature-induced phase differences in a near-Earth gravitational field and examine how they depend on storage time, frequency splitting and array height. The three-arm geometry also offers the possibility of testing Born's rule in curved spacetime through measurements of higher-order interference~\cite{Covey2025}.

\section{A clock stored in a memory array}
\label{sec:architecture}

We consider an interferometer with $n$ spatially separated arms, each containing quantum memories capable of storing the two frequency components of a photon. As illustrated in Fig.~\ref{fig:architecture}, the photon is distributed among the arms by a balanced multiport beam splitter. After storage and retrieval, a second multiport recombines the optical fields. The probabilities of detecting the photon at the different output ports depend on the phases accumulated in the individual arms. In the following, we describe the distribution, storage and recombination operations before considering the influence of the gravitational field.

We consider memories at fixed spatial positions $\boldsymbol{x}_m$ in the spacetime of a planetary system approximately described by the stationary metric encoded in the line element
\begin{equation}
\dd s^2=-\Theta^2(\boldsymbol{x})(c\dd t + \xi_i\dd x^i)^2  +  g_{ij}(\boldsymbol{x})\dd x^i\dd x^j.
\label{eq:staticmetric}
\end{equation}
We choose the coordinates to be co-rotating and 
the proper time of a stationary reference observer at the position $\boldsymbol{x}_o$ of the photon source as the time coordinate $t$. Following the notation of Ref.~\cite{Barzel2024}, we introduce the redshift factor $\Theta(\boldsymbol{x})=1+z(\boldsymbol{x})$, where $z(\boldsymbol{x})$ is the redshift with respect to this reference observer~\cite{Philipp2017}. Throughout this work, we consider the weak field regime, where $|z(\boldsymbol{x})|\ll 1$, $|\xi_i|\ll 1$, $g_{ij}=\delta_{ij}+h_{ij}$, and $|h_{ij}|\ll 1$. In this case, the dominant relativistic effect on the quantum memory networks considered in this article is gravitational time dilation governed by $\Theta(\boldsymbol{x})$ through the relation between the reference time and the proper time of stationary observers at the locations $\boldsymbol{x}_m$ of the quantum memories
\begin{equation}
    \tau_m=\Theta(\boldsymbol{x}_m)t.
\label{eq:localpropertime}
\end{equation}
In particular, $\xi_i$ and $h_{ij}$ can be neglected and coordinate separations between quantum memories can be identified with their physical distances to leading order. For the gravitational field of the earth, we can write the redshift with respect to the reference observer which we chose to be co-moving with the photon source and co-rotating with Earth as
\cite{Philipp2020rel}
\begin{equation}
    \begin{aligned}
        z(\boldsymbol{x})&=&(W(\boldsymbol{x})- W_{o})/c^2 \,,\quad \text{where}\\
        W(\boldsymbol{x})&=& -GM/R(\boldsymbol{x}) - v_{\mathrm{orb}}(\boldsymbol{x})^2/2\,,
    \end{aligned}
\end{equation}
$W_{o}=W(\boldsymbol{x}_o)$, $R(\boldsymbol{x})$ and $v(\boldsymbol{x})$ are the corresponding radial distance from the center of Earth and the orbital velocity of the co-rotating frame, respectively, $G$ is Newton's gravitational constant, and $M$ is the mass of the earth.
 For planetary environments such as Earth or the Moon, we neglect gravitational frame dragging but retain the kinematic time dilation due to co-rotation through the centrifugal contribution to $W(\boldsymbol{x})$. This contribution can become relevant for memory nodes at different latitudes or for ground-to-satellite configurations.

\subsection{Distribution, storage and retrieval}
\label{sec:memory}

We consider a single photon prepared in a superposition of two frequency bins,
\begin{equation}
\ket{\psi_{\mathrm{freq}}}
=\frac{1}{\sqrt{2}}\left(
\ket{\Omega_1}
+\ee^{\ii\varphi_{\mathrm{in}}}\ket{\Omega_2}
\right),
\label{eq:clockstate}
\end{equation}
where $\Omega_\alpha$ are the angular frequencies of the two bins, 
$\omega_c\equiv\Omega_2-\Omega_1$ is their frequency difference, 
and $\varphi_{\mathrm{in}}$ is their initial relative phase.

The photon enters input port $p=0$ of a Fourier multiport beam splitter~\cite{Lim2005}. Such a device generalizes the balanced two-port beam splitter to $n$ input and $n$ output ports, with the three-port device commonly referred to as a tritter~\cite{Reck1994,Zukowski1997,Clements2016,Spagnolo2013}.

Let $\hat a_{p,\alpha}^\dagger$ denote the creation operator for a photon in frequency bin $\alpha$ at input port $p$. The full input state is then
\begin{equation}
\ket{\Psi_{\mathrm{in}}}
=\frac{1}{\sqrt{2}}\left(
\hat a_{0,1}^{\dagger}
+\ee^{\ii\varphi_{\mathrm{in}}}\hat a_{0,2}^{\dagger}
\right)\ket{\vac}.
\end{equation}

The matrix elements of the Fourier multiport are
\begin{equation}
(F_n)_{mp}=\frac{1}{\sqrt n}\ee^{2\pi\ii mp/n},
\qquad m,p=0,\ldots,n-1,
\label{eq:Fn}
\end{equation}
where $p$ labels the input ports and $m$ labels the output ports connected to the memory arms. The matrices for $n=2$ and $n=3$ are given explicitly in Appendix~\ref{app:fouriermultiports}.

We assume that the multiport acts identically on both frequency components. Denoting the creation operators of the arm modes by $\hat b_{m,\alpha}^\dagger$, the transformation is given by
\begin{equation}
\hat a_{p,\alpha}^{\dagger}\longrightarrow
\sum_{m=0}^{n-1}(F_n)_{mp}\hat b_{m,\alpha}^{\dagger}.
\label{eq:firstmultiport}
\end{equation}

\begin{figure}[t]
    \centering
    \includegraphics[width=0.48\textwidth]{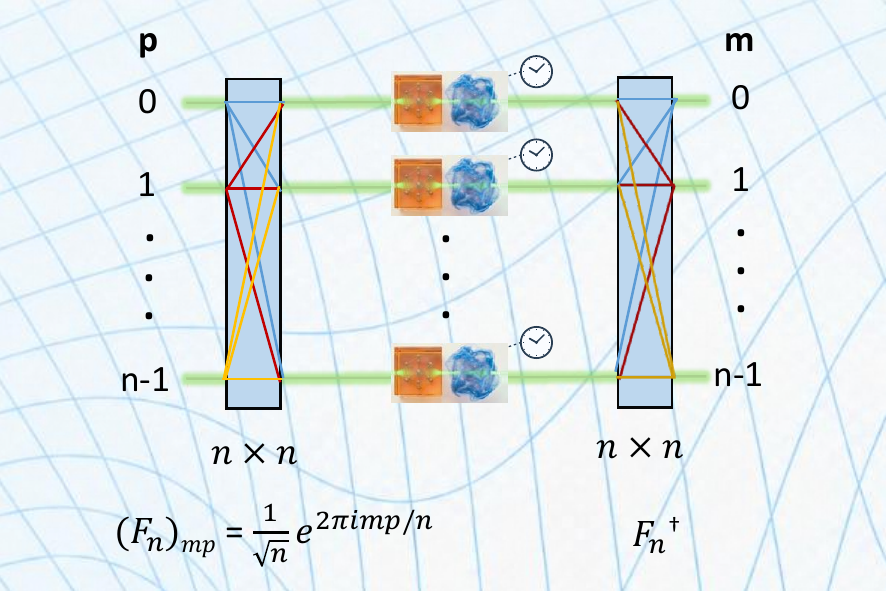}
    \caption{Quantum memory interferometry in curved spacetime.  A Fourier multiport $F_n$ coherently distributes a two-frequency photonic excitation among $n$ pairs of spatially separated quantum memories, illustrated here by rare-earth-ion-doped crystals and cold atomic gases. The two frequency components are stored in these memories for local proper times $\tau_m$. Following coherent retrieval, an inverse Fourier multiport $F_n^\dagger$ recombines the optical fields, converting the accumulated relative phases into measurable interference patterns at the output ports. The curved grid schematically represents the gravitational background. Local reference clocks at each memory node ensure that the proper storage duration is the same at all nodes ($\tau_m=\tau_s$).}
    \label{fig:architecture}
\end{figure}

After distribution, the state is

\begin{equation}
\ket{\Psi^{(1)}}=\frac{1}{\sqrt{2n}}\sum_{m=0}^{n-1}
\left(\hat b_{m,1}^{\dagger}+\ee^{\ii\varphi_{\mathrm{in}}}\hat b_{m,2}^{\dagger}\right)\ket{\vac}.
\label{eq:uniformpathsuperposition}
\end{equation}
At this stage, the spatial and frequency degrees of freedom are still separable. Each of the $n$ arms contains quantum memories for the two frequency components, as illustrated in Fig.~\ref{fig:architecture}.
Each frequency component is mapped to a collective excitation $\hat S_{m,\alpha}$, treated as bosonic in the low-excitation regime in the respective quantum memories~\cite{Hammerer2010,Heshami2016}. We assume complete write and read transfer and coherent storage. The write pulse contributes a phase $\phi^w_{m\alpha}$, the excitation evolves at angular frequency $\nu_{m\alpha}$ for local proper time $\tau_m$, and the read pulse contributes $-\phi^r_{m\alpha}$. The resulting map to the retrieved mode $\hat c_{m,\alpha}$ is
\begin{equation}
\hat b_{m,\alpha}^{\dagger}\longrightarrow
\ee^{\ii Q_{m\alpha}}\hat c_{m,\alpha}^{\dagger},
\qquad
Q_{m\alpha}=\phi^w_{m\alpha}-\phi^r_{m\alpha}+\nu_{m\alpha}\tau_m.
\label{eq:phasechain}
\end{equation}
The swap operations that give this map are specified in Appendix~\ref{app:heisenbergswaps}~\cite{Choi2011}. The phase of each retrieved frequency component contains contributions from both the evolution of the memory excitation and the phases of the write and read control fields. Together, these determine the effective clock evolution during storage. When the relative phase between the two frequency components differs from one arm to another, entanglement develops between the spatial and frequency degrees of freedom.

Following Ref.~\cite{Barzel2024}, we assume local time and frequency references at each memory node. The control fields remain phase coherent over the entire storage interval, and the proper storage duration is the same at all nodes,
\begin{equation}
\tau_m=\tau_s,\qquad m=0,\ldots,n-1.
\label{eq:equalstoragetimes}
\end{equation}
We adopt this local timing convention for simplicity and for consistency with Refs.~\cite{Barzel2024, Gundogan2026Clock}. As shown in Appendix~\ref{app:globalsync}, a common timing unit can instead trigger the write and read pulses, with an independent control laser stabilized to the local transition of each memory. This arrangement may simplify the implementation by removing the need to enforce equal local proper storage durations and to retune the control frequencies to the gravitationally shifted input photons, although the differential control phase evolution must still be stable.

\begin{figure*}[!t]
\centering
\resizebox{\textwidth}{!}{%
\begin{tikzpicture}[>=Latex, font=\small,
  stage/.style={draw=black!65,rounded corners=2pt,minimum height=1.05cm,
    text width=2.0cm,align=center,inner sep=3pt,fill=white},
  flow/.style={->,line width=0.7pt}]
\node[stage] (input) at (0,0) {two-bin input\\$\hat a^\dagger_{0,\alpha}$};
\node[stage] (first) at (2.3,0) {distribution\\$F_n$};
\node[stage] (write) at (4.6,0) {write\\$\hat b_{m,\alpha}\rightarrow\hat S_{m,\alpha}$};
\node[stage] (store) at (6.9,0) {storage at $x_m$\\$e^{i\nu_{m\alpha}\tau_m}$};
\node[stage] (read) at (9.2,0) {read\\$\hat S_{m,\alpha}\rightarrow\hat c_{m,\alpha}$};
\node[stage] (bias) at (11.5,0) {arm bias\\$\varphi_m$};
\node[stage] (second) at (13.8,0) {recombination\\$F_n^\dagger$};
\node[stage] (out) at (16.1,0) {port counting\\$\hat d^\dagger_{j,\alpha}$};
\foreach \a/\b in {input/first,first/write,write/store,store/read,read/bias,bias/second,second/out}
  \draw[flow] (\a)--(\b);
\begin{scope}[on background layer]
\node[draw=black!25,fill=black!3,rounded corners=3pt,fit=(write)(store)(read),
  inner xsep=0.12cm,inner ysep=0.17cm] (mem) {};
\end{scope}
\node[above=0.13cm of mem] {memory array};
\node[below=0.42cm of store] {$Q_{m\alpha}=\phi^w_{m\alpha}-\phi^r_{m\alpha}+\nu_{m\alpha}\tau_m$};
\node[below=0.28cm of second,align=center] {local time references\\$\tau_m=\tau_s$};
\end{tikzpicture}%
}
\caption{Clock interferometer with quantum memories. A Fourier multiport distributes the photon among $n$ arms, where the two frequency components are stored and retrieved. The write and read events are separated by the same local proper time $\tau_s$ at each memory node. Control phases enter through $Q_{m\alpha}$, while an adjustable phase $\varphi_m$ controls the relative phases before recombination.}
\label{fig:operatorchain}
\end{figure*}
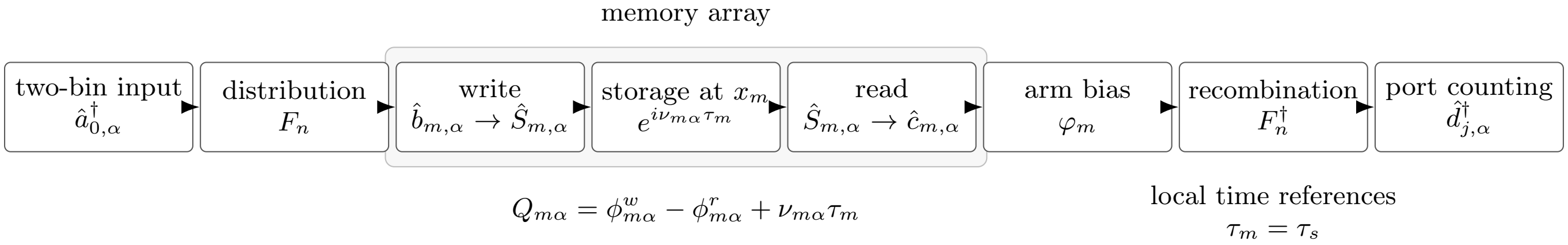

The change in the relative phase between the two frequency components due to storage and retrieval is given by
\begin{equation}
\begin{aligned}
\delta_m&\equiv Q_{m2}-Q_{m1} \\
& =(\nu_{m2}-\nu_{m1})\tau_m  + (\phi^w_{m2}-\phi^w_{m1})-(\phi^r_{m2}-\phi^r_{m1}),
\end{aligned}
\label{eq:deltam}
\end{equation}
For equivalent quantum memories and equal local proper storage times, the first term in Eq.~\eqref{eq:deltam} is the same in all arms. The gravitational contribution to the differences in $\delta_m$ therefore arises from the differential control phases, since the local control laser frequencies depend on the gravitationally shifted frequencies of the incident photons. Figure~\ref{fig:operatorchain} shows the sequence.

\subsection{Recombination and detection}
\label{sec:output}

After retrieval, an adjustable phase $\varphi_m$ is applied equally to the two frequency components in arm $m$. The modes are then recombined with $F_n^\dagger$,
\begin{equation}
\hat c_{m,\alpha}^{\dagger}\longrightarrow
\ee^{\ii\varphi_m}\sum_{j=0}^{n-1}(F_n^\dagger)_{jm}\hat d_{j,\alpha}^{\dagger},
\label{eq:secondmultiport}
\end{equation}
where $j$ labels the output port. This gives
\begin{equation}
\ket{\Psi_{\mathrm{out}}}=\frac{1}{\sqrt2}\sum_{j=0}^{n-1}
\left(A_j^{(1)}\hat d_{j,1}^{\dagger}+\ee^{\ii\varphi_{\mathrm{in}}}A_j^{(2)}\hat d_{j,2}^{\dagger}\right)\ket{\vac},
\label{eq:outputstate}
\end{equation}
with
\begin{equation}
A_j^{(\alpha)}=\frac1n\sum_{m=0}^{n-1}
\exp\!\left[\ii(Q_{m\alpha}+\varphi_m)-\frac{2\pi\ii jm}{n}\right].
\label{eq:branchamplitudes}
\end{equation}
A detector that resolves the frequency reports the joint probability $P_j^{(\alpha)}=|A_j^{(\alpha)}|^2/2$. If the measurement does not mix or resolve the bins, their orthogonal outcomes are added:
\begin{equation}
P_j=\frac12\sum_{\alpha=1}^2\left|A_j^{(\alpha)}\right|^2.
\label{eq:unresolvedP}
\end{equation}
In this case, interference occurs between paths within each bin. The initial inter-bin phase $\varphi_{\mathrm{in}}$ is absent from $P_j$, although it can be recovered by coherently mixing the bins before counting~\cite{Clemmen2016,Lu2018}.
The measurement operators corresponding to the probabilities $P_j$ are given in Appendix~\ref{app:measurements}.

Introducing the mean phase $\bar Q_m=(Q_{m1}+Q_{m2})/2$ and using the relative phase $\delta_m$ defined in Eq.~\eqref{eq:deltam}, we can combine the contributions of the two frequency components in Eq.~\eqref{eq:unresolvedP} to obtain
\begin{equation}
\begin{aligned}
P_j=\frac1n+\frac2{n^2}\sum_{m<m'}&\mathcal{V}_{mm'}\\
&\times\cos\!\left[\bar Q_{m'}-\bar Q_m-\eta_{j,mm'}^{(\varphi)}\right],
\end{aligned}
\label{eq:pairwiseP}
\end{equation}
where
\begin{equation}
\eta_{j,mm'}^{(\varphi)}=\frac{2\pi j}{n}(m'-m)-(\varphi_{m'}-\varphi_m)
\label{eq:etadef}
\end{equation}
accounts for the phases introduced by the recombination multiport and the adjustable arm phases. The envelope function associated with interference between arms $m$ and $m'$ is
\begin{equation}
\mathcal{V}_{mm'}=\cos\!\left(\frac{\delta_{m'}-\delta_m}{2}\right).
\label{eq:envelopefunction}
\end{equation}
Each pair of arms contributes an oscillatory term governed by the difference of their mean phases, modulated by the envelope function $\mathcal{V}_{mm'}$. The magnitude of this function determines the visibility of interference between the corresponding pair of arms.

\subsection{Entanglement dynamics}
\label{sec:entanglementdynamics}

The envelope functions introduced in Eq.~\eqref{eq:envelopefunction} are directly related to the entanglement between the spatial and frequency degrees of freedom of the photon. After retrieval from the memories, the state can be written as
\begin{equation}
\ket{\Psi_{\mathrm{ret}}}=\frac{1}{\sqrt n}\sum_{m=0}^{n-1}\ee^{\ii Q_{m1}}\ket{m}\otimes\ket{\chi_m},
\label{eq:retrievedpathfrequency}
\end{equation}
where $\ket{m}$ denotes the spatial state associated with arm $m$ and
\begin{equation}
\ket{\chi_m}=\frac{1}{\sqrt2}\left(\ket{\Omega_1}+\ee^{\ii(\varphi_{\mathrm{in}}+\delta_m)}\ket{\Omega_2}\right)
\label{eq:localfrequencystate}
\end{equation}
is the corresponding frequency state. The overlap between the frequency states associated with two different arms is
\begin{equation}
\begin{aligned}
\braket{\chi_m}{\chi_{m'}}&=\frac{1+\ee^{\ii(\delta_{m'}-\delta_m)}}{2}=\ee^{\ii(\delta_{m'}-\delta_m)/2}\mathcal{V}_{mm'}.
\end{aligned}
\label{eq:frequencyoverlap}
\end{equation}

Tracing out the frequency degree of freedom, we obtain the reduced spatial density operator
\begin{equation}
\rho_{\mathrm{sp}}=\frac1n\sum_{m,m'=0}^{n-1}\ee^{\ii(Q_{m1}-Q_{m'1})}\braket{\chi_{m'}}{\chi_m}\ket{m}\bra{m'}.
\label{eq:reducedspatialstate}
\end{equation}
Its purity is given by
\begin{equation}
\begin{aligned}
\mathcal{P}&=\operatorname{Tr}(\rho_{\mathrm{sp}}^2) =\frac1n+\frac2{n^2}\sum_{m<m'}\mathcal{V}_{mm'}^2.
\end{aligned}
\label{eq:spatialpurity}
\end{equation}
Since the total state is pure, the linear entropy of the reduced spatial state quantifies the entanglement between the spatial and frequency degrees of freedom,
\begin{equation}
\begin{aligned}
S_{\mathrm L}&=1-\operatorname{Tr}(\rho_{\mathrm{sp}}^2)=\frac2{n^2}\sum_{m<m'}\left(1-\mathcal{V}_{mm'}^2\right).
\end{aligned}
\label{eq:linearentropy}
\end{equation}
Using Eq.~\eqref{eq:envelopefunction}, we can equivalently express the linear entropy in terms of the relative phases as
\begin{equation}
S_{\mathrm L}=\frac12\left(1-\frac1{n^2}\left|\sum_{m=0}^{n-1}\ee^{\ii\delta_m}\right|^2\right).
\label{eq:linearentropyphasor}
\end{equation}

For $n=2$, we recover the relation $S_{\mathrm L}=(1-\mathcal{V}_{01}^2)/2$. For arbitrary $n$, the linear entropy vanishes when all relative phases $\delta_m$ coincide modulo $2\pi$ and reaches its maximum value of $1/2$ when $\sum_m\exp(\ii\delta_m)=0$. This maximum is independent of the number of arms because the Hilbert space of the frequency degree of freedom is two-dimensional. In contrast to the two-arm case, maximal entanglement for $n>2$ can occur even when the individual pairwise visibilities remain nonzero. The adjustable arm phases and the recombination multiport act only on the spatial degree of freedom and therefore leave the linear entropy unchanged. In Sec.~\ref{sec:hom}, we extend the discussion of entanglement dynamics to three photons and relate the corresponding linear entropy to three-photon coincidence measurements.

\section{Gravitational phase accumulation}
\label{sec:gravity}

Following Ref.~\cite{Barzel2024}, we consider quantum memories based on $\Lambda$ systems, for which the local storage excitation frequency $\nu_{m\alpha}$ and the local control laser frequency $\tilde{\Omega}_{m\alpha}^{(c)}$ satisfy
\begin{equation}
\nu_{m\alpha}+\tilde{\Omega}_{m\alpha}^{(c)}=\tilde{\Omega}_{m\alpha}=\frac{\Omega_\alpha}{\Theta(\boldsymbol{x}_m)},
\label{eq:localfrequencycondition}
\end{equation}
where $\tilde{\Omega}_{m\alpha}$ is the frequency of the incident photon measured in the local rest frame of memory $m$. For phase coherent write and read pulses derived from the same local control field, the contribution to the control phase difference that depends on the storage time is $\tilde{\Omega}_{m\alpha}^{(c)}\tau_s$. Furthermore, we assume that fixed offsets of the control phases are compensated, apart from a phase common to both frequency components, which can be absorbed into $\varphi_m$. Under these assumptions, we can write $\phi^w_{m\alpha}-\phi^r_{m\alpha}= \tilde{\Omega}_{m\alpha}^{(c)}\tau_s$ and Eqs.~\eqref{eq:phasechain} and \eqref{eq:deltam} give
\begin{equation}
\begin{aligned}
Q_{m\alpha}&=\frac{\Omega_\alpha\tau_s}{\Theta(\boldsymbol{x}_m)}, \quad \text{and} & \quad \delta_m = \frac{\omega_c\tau_s}{\Theta(\boldsymbol{x}_m)},
\end{aligned}
\label{eq:calibratedQ}
\end{equation}
respectively, where $\omega_c=\Omega_2-\Omega_1$.
Introducing the difference between the inverse redshift factors at two memory positions,
\begin{equation}
\Delta_{mm'}=\frac{1}{\Theta(\boldsymbol{x}_{m'})}-\frac{1}{\Theta(\boldsymbol{x}_m)},
\label{eq:inverseredshiftdifference}
\end{equation}
and the mean optical frequency $\bar\Omega=(\Omega_1+\Omega_2)/2$, we obtain from Eq.~\eqref{eq:pairwiseP}
\begin{equation}
P_j=\frac1n+\frac2{n^2}\sum_{m<m'}\mathcal{V}_{mm'}\cos\!\left[\bar\Omega\tau_s\Delta_{mm'}-\eta_{j,mm'}^{(\varphi)}\right],
\label{eq:carrierenvelope}
\end{equation}
with the envelope functions
\begin{equation}
\mathcal{V}_{mm'}=\cos\Phi_{mm'}^{(\env)},\quad\text{where}\quad
\Phi_{mm'}^{(\env)}=\frac{\omega_c\tau_s}{2}\Delta_{mm'}
\label{eq:gravitationalenvelope}
\end{equation}
is the envelope phase. The entanglement dynamics given by Eq.~\eqref{eq:linearentropy} are thus governed by the optical frequency difference $\omega_c$ and the differences between the inverse redshift factors at the memory positions.

\subsection{Spatial variation of the redshift}
\label{sec:curvature}

Let us consider a one-dimensional quantum memory array with nodes along the line $\boldsymbol{x}=(x,y_0,z_0)$  with $x$ varying along the array, and its center at $\boldsymbol{x}_0=(x_0,y_0,z_0)$. We expand the inverse redshift factor around the center,
\begin{equation}
\Theta^{-1}(\boldsymbol{x})=\Theta^{-1}(\boldsymbol{x}_0)+\kappa x+\frac12\chi x^2+O(x^3),
\label{eq:redshiftexpansion}
\end{equation}
where $\kappa=\partial_x\Theta^{-1}(\boldsymbol{x})|_{\boldsymbol{x}_0}$ and $\chi=\partial^2_x\Theta^{-1}(\boldsymbol{x})|_{\boldsymbol{x}_0}$. In the weak field limit, $\chi\simeq -\partial^2_x W(\boldsymbol{x})|_{\boldsymbol{x}_0}/c^2$. Throughout this work, curvature refers to  the contribution of the second derivative of the gravitational potential to $\chi$, commonly denoted as gravity gradient.

We retain terms up to second order and consider $n$ equally spaced memories at positions
\begin{equation}
x_m=\left(m-\frac{n-1}{2}\right)d,
\qquad m=0,\ldots,n-1,
\label{eq:equallyspacedarms}
\end{equation}
where $d$ is the separation between neighboring memories. The differences between the inverse redshift factors in Eq.~\eqref{eq:inverseredshiftdifference} are then given by
\begin{equation}
\Delta_{mm'}=(m'-m)d\left[\kappa+\frac{\chi d}{2}\bigl(m'+m-(n-1)\bigr)\right].
\label{eq:Deltammcurvature}
\end{equation}
For $\chi\neq0$, the phase differences between pairs of memories with equal separations depend on their positions along the array. For two memories at $x=\pm d/2$, the quadratic terms in the differences between the inverse redshift factors  cancel, leaving $\Delta_{01}=\kappa d$.

\subsection{Three equally spaced memories}
\label{sec:threeequallyspaced}

For three memories at $x_0=-d$, $x_1=0$ and $x_2=d$, subtracting the inverse redshift differences between neighboring memories gives
\begin{equation}
\Delta_{12}-\Delta_{01}=d^2\mathcal C_d
\label{eq:Deltadifference}
\end{equation}
where 
\begin{equation}
\mathcal C_d=\frac{\Theta^{-1}(d)-2\Theta^{-1}(0)+\Theta^{-1}(-d)}{d^2} 
\label{eq:exactdifference}
\end{equation}
is the second spatial difference of the inverse redshift factor. Using the power series expansion of the redshift factors, we find 
\begin{equation}
\begin{aligned}
\Delta_{01}&=\kappa d-\frac12\chi d^2,\\
\Delta_{12}&=\kappa d+\frac12\chi d^2,\\
\Delta_{02}&=2\kappa d.
\end{aligned}
\label{eq:tritterdifferences}
\end{equation}
and $C_d\simeq \chi$. Thus, with three equally spaced memories, the quadratic contribution to the redshift factor can be extracted from the time-dependence of the envelope function. 
Alternatively, the position of the central memory can be chosen such that $\Delta_{01}=\Delta_{12}$ even in the presence of curvature, resulting in periodic collapses and revivals of the single-photon path--frequency coherence.

\section{Signals near Earth's surface}
\label{sec:earth}

For a vertical array near Earth, the redshift gradient decreases with height because the gravitational acceleration decreases. Approximating Earth by a nonrotating spherical source for the small heights considered in this work, gives
\begin{equation}
\kappa_\Earth\simeq-\frac{g_\Earth}{c^2},
\qquad
\chi_\Earth\simeq\frac{2g_\Earth}{R_\Earth c^2}.
\label{eq:kappachiEarth}
\end{equation}
With $g_\Earth\simeq9.81~\mathrm{m\,s^{-2}}$ and $R_\Earth=6.371\times10^6~\mathrm m$, these coefficients are $-1.09\times10^{-16}~\mathrm{m^{-1}}$ and $3.43\times10^{-23}~\mathrm{m^{-2}}$, respectively.

We take a total height $H=10^3$~m, so that $d=5\times10^2$~m, and choose $\lambda_1=1550$~nm and $\lambda_2=580$~nm. These frequencies give a splitting $f_c=\omega_c/(2\pi)=323.47$~THz and a mean optical frequency $\bar\Omega/(2\pi)=355.15$~THz. 

After ten seconds, the adjacent-baseline redshift produces the envelope phase
\begin{equation}
\Phi_{\env}^{(\nn)}=\frac{\omega_c\tau_s}{2}|\Delta_{01}|\simeq555~\mathrm{rad},
\label{eq:neighenvphase}
\end{equation}
while the difference between the two adjacent envelope phases is
\begin{equation}
\delta\Phi_\chi^{(\env)}=\frac{\omega_c\tau_s}{2}|\chi_\Earth|d^2
\simeq8.7\times10^{-2}~\mathrm{rad}.
\label{eq:curvenvphase}
\end{equation}
The ratio is set by $|\chi_\Earth|d/|\kappa_\Earth|\simeq H/R_\Earth\simeq1.6\times10^{-4}$. Over ten seconds of storage, the spatial variation of Earth's gravitational gradient thus gives rise to a relative envelope phase approaching $0.1$~rad. The carrier phase is about $1.2\times10^3$~rad over the same interval.

For three equally spaced memories, the first-order contributions in $\chi$ from the two neighboring pairs cancel when all adjustable arm phases are zero. To avoid this cancellation, we choose $\varphi_0=\varphi_2=0$ and $\varphi_1=\pi/2$. The resulting first-order response to curvature improves the sensitivity as shown in Appendix~\ref{app:curvaturesensitivity}. Figure~\ref{fig:earth}(a) shows the corresponding output probabilities calculated using Eqs.~\eqref{eq:carrierenvelope} and \eqref{eq:tritterdifferences}. While the linear redshift governs the overall oscillatory behaviour, curvature changes the output probabilities by order $10^{-6}$--$10^{-5}$ over the first second. Figure~\ref{fig:earth}(b) isolates this contribution through
\begin{equation}
\Delta P_j^{(\chi)}=P_j(\kappa_\Earth,\chi_\Earth)-P_j(\kappa_\Earth,0),
\label{eq:DeltaPchi}
\end{equation}
using the same linear gradient in both profiles. The resulting probability shifts quantify the curvature signal, whose measurement precision depends on the detected photon rate and the stability of the control and propagation phases.

\begin{figure*}[!tbp]
\centering
\includegraphics[width=0.49\textwidth]{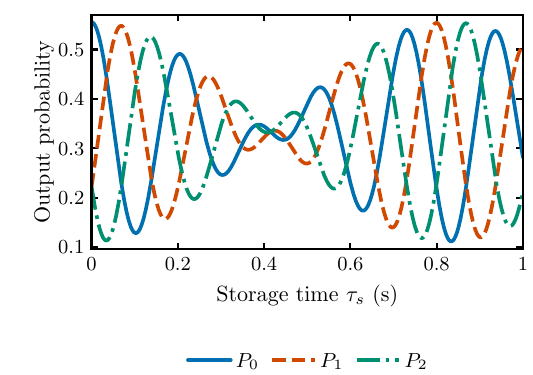}\hfill
\includegraphics[width=0.49\textwidth]{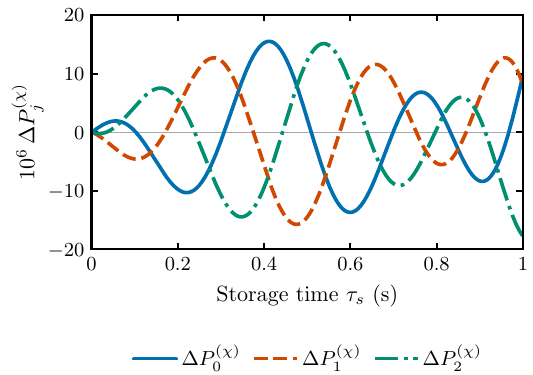}
\caption{Near-Earth signal for a $100$~m tritter with $780$~nm and $606$~nm components and arm phases $(0,\pi/2,0)$. (a) Output probabilities $P_j$ for detection without frequency resolution as a function of local proper storage time $\tau_s$. (b) Curvature contribution $\Delta P_j^{(\chi)}$ relative to a linear redshift profile with the same $\kappa_\Earth$, plotted in units of $10^{-6}$.}
\label{fig:earth}
\end{figure*}

\begin{figure*}[!tbp]
\centering
\includegraphics[width=0.49\textwidth]{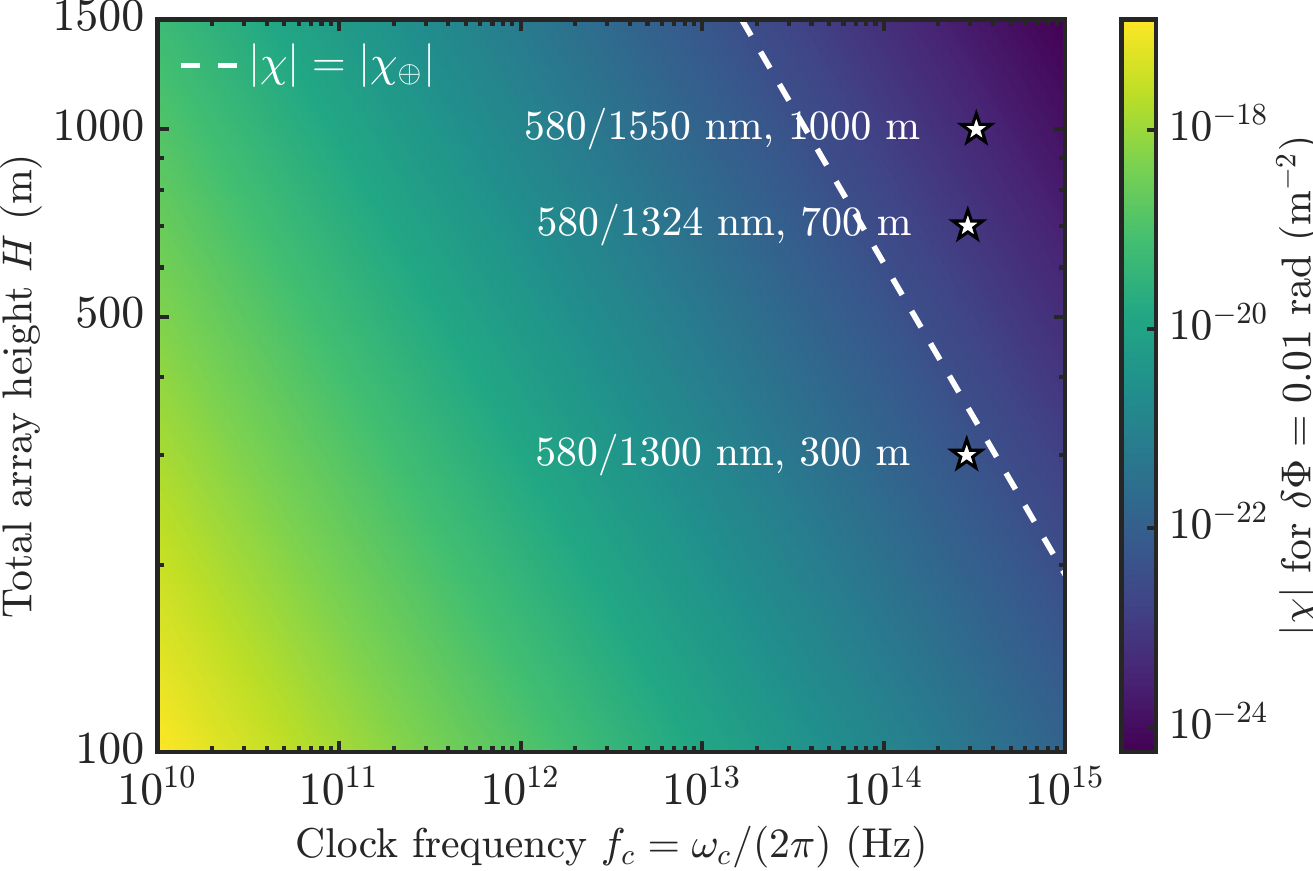}\hfill
\includegraphics[width=0.49\textwidth]{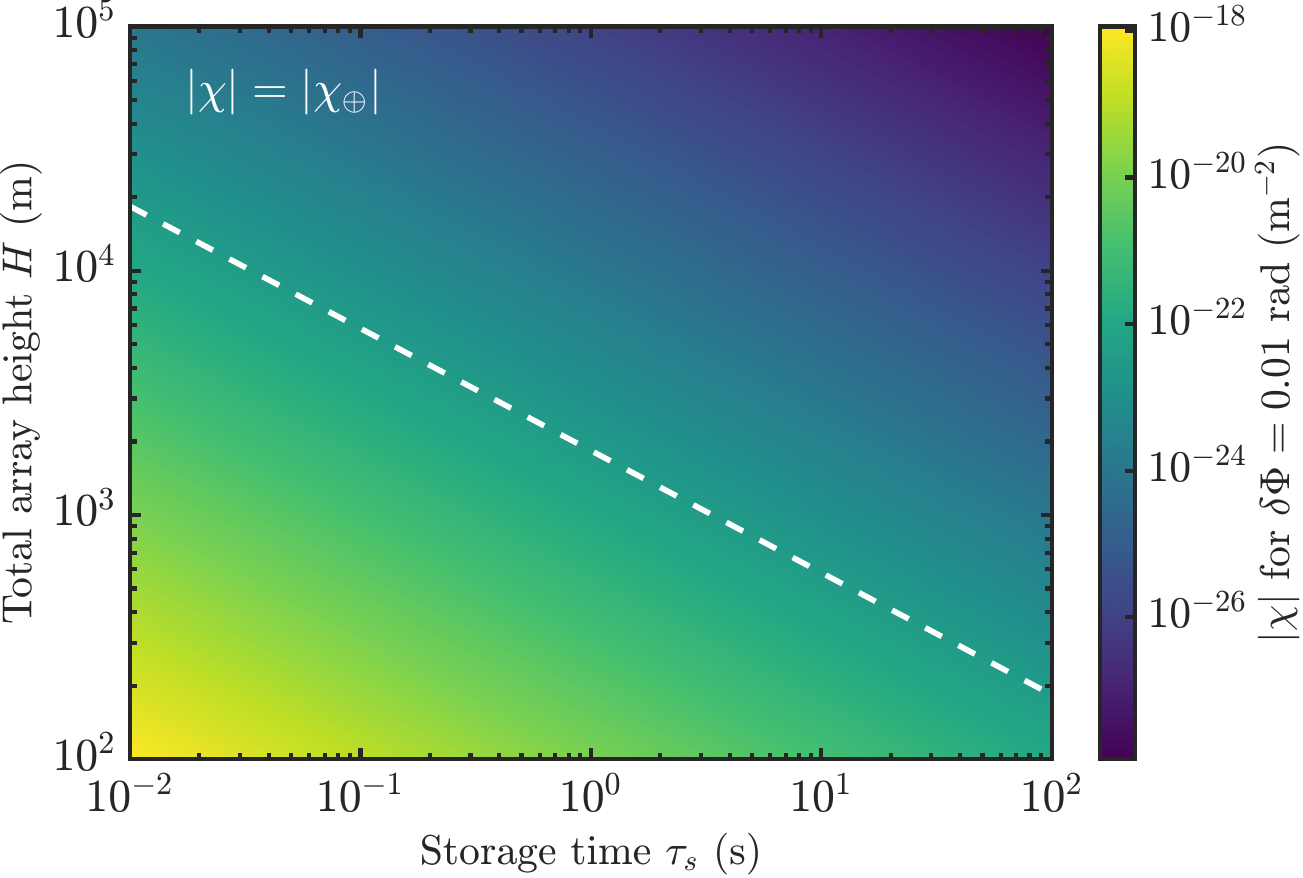}
\caption{Magnitude of the quadratic redshift coefficient required to produce a $10^{-2}$~rad difference between adjacent envelope phases, as defined in Eq.~\eqref{eq:chiref}. (a) Dependence on clock frequency $f_c=\omega_c/(2\pi)$ and total array height $H$ for a storage time of $10$~s. The stars mark wavelength pairs of $580/1300$~nm, $580/1324$~nm and $580/1550$~nm at total array heights of $300$, $700$ and $1000$~m, respectively. (b) Dependence on storage time $\tau_s$ and array height $H$ for the $780$~nm/$606$~nm wavelength pair. In both panels the white dashed contour satisfies $\chi_{10^{-2}\,\mathrm{rad}}=|\chi_\Earth|$; above it, Earth's curvature produces a phase difference larger than the reference value.}
\label{fig:benchmarks}
\end{figure*}

The dependence on the clock and geometry can be expressed through the envelope phase difference
\begin{equation}
\delta\Phi_\chi^{(\env)}=\frac{\omega_c\tau_s}{8}\chi H^2.
\label{eq:deltaPhiEnv}
\end{equation}
Longer storage allows the rate difference to accumulate for longer, while increasing the height enlarges both the separation of each pair and the difference in gradient between the pairs. The response is consequently linear in $\tau_s$ and quadratic in $H$. For a chosen reference phase $\delta\Phi_{\mathrm{ref}}$, the corresponding magnitude of the quadratic coefficient is
\begin{equation}
\chi_{\delta\Phi_{\mathrm{ref}}}(H,\omega_c;\tau_s)
=\frac{8\,\delta\Phi_{\mathrm{ref}}}{\omega_c\tau_sH^2}.
\label{eq:chiref}
\end{equation}
Figure~\ref{fig:benchmarks} uses $\delta\Phi_{\mathrm{ref}}=10^{-2}$~rad as a reference phase scale, rather than a statistical detection threshold. The dashed contour in each panel marks the combinations of parameters for which Earth's curvature produces this phase; the required curvature is smaller than $|\chi_\Earth|$ above the contour.

Figure~\ref{fig:benchmarks}(a) shows how increasing the clock frequency and array height reduces the required curvature for a fixed storage time of $10$~s. The three markers illustrate wavelength pairs of $580/1300$~nm, $580/1324$~nm and $580/1550$~nm at total heights of $300$, $700$ and $1000$~m, respectively. For Earth's curvature, these configurations yield adjacent envelope phase differences of approximately $6.9\times10^{-3}$, $3.8\times10^{-2}$ and $8.7\times10^{-2}$~rad in magnitude. The latter two exceed the reference phase scale, illustrating how larger clock splittings and array heights can bring the curvature signal into the $10^{-2}$--$10^{-1}$~rad range.

Figure~\ref{fig:benchmarks}(b) shows the complementary dependence on storage time and height for the $780$~nm/$606$~nm wavelength pair used in Fig.~\ref{fig:earth}. At $H=100$~m and $\tau_s=1$~s, the reference phase corresponds to $\chi_{10^{-2}\,\mathrm{rad}}\simeq1.15\times10^{-20}~\mathrm{m^{-2}}$, about $340$ times Earth's value. Along the Earth contour, a storage time of $1$~s corresponds to a height of about $1.8$~km, while a storage time of $10$~s reduces this height to about $580$~m. The same phase would be reached at $H=100$~m after roughly $340$~s of storage, beyond the time range shown. For the larger array heights considered in Fig.~\ref{fig:benchmarks}(b), extending over tens of kilometres, the latitude-dependent centrifugal contribution to the redshift profile becomes increasingly relevant. Such extended baselines, including ground-to-satellite configurations, are particularly interesting for the three-photon protocol discussed in Sec.~\ref{sec:hom}, owing to its reduced sensitivity to optical path fluctuations.

\section{Three-photon interference}
\label{sec:hom}

The carrier in Eq.~\eqref{eq:carrierenvelope} arises because the interfering branches place the photon in different arms. A phase added to one arm therefore changes the phase between branches. This contribution cancels if every branch has the same photon occupation in each arm and the alternatives differ only in their frequency assignment, as in the two-photon clock interferometer of Refs.~\cite{Barzel2024,Gundogan2026Clock}. With two photons distributed among three arms, a superposition involving all three memories necessarily contains different spatial occupations. As in the single-photon case, interference between these alternatives remains sensitive to phases common to both frequency components in each arm. The two-photon scheme therefore does not offer the same cancellation of the optical carrier as a state with one photon in each of the three arms. Therefore, we now consider an input state of three photons, one in each arm, in which the quantum superposition is encoded in the frequency of the photons rather than in their spatial occupation. For three arms, we prepare the state
\begin{equation}
\begin{aligned}
\ket{\Psi^{(3)}_{\HOM}}=\frac{1}{\sqrt{3}}\bigl(
&\ket{122}_{\Omega}
+\ee^{\ii\psi_1}\ket{212}_{\Omega}\\
&+\ee^{\ii\psi_2}\ket{221}_{\Omega}
\bigr),
\end{aligned}
\label{eq:hominput}
\end{equation}
which represents a three-qubit W state~\cite{Dur2000}. The three entries in each ket denote the frequency bins of the photons in arms $0$, $1$ and $2$, respectively. For example, $\ket{122}_\Omega$ describes the configuration in which the photon in the lower arm occupies frequency bin~1, while the photons in the middle and upper arms occupy bin~2. The superposition thus determines which of the three arms contains the bin~1 photon, with the relative phases $\psi_1$ and $\psi_2$ set during state preparation. The three photons are directed to their respective quantum memories, where coherent storage maps the photonic W state onto a W state of the memory excitations. The generation of three-photon W states entangled in frequency has been proposed in Ref.~\cite{Menotti2016} and demonstrated experimentally by Fang et al.~\cite{Fang2019} using spontaneous four-wave mixing in an optical fiber. In the latter experiment, the desired state is obtained by postselection on the detection of one photon in each spatial mode. For our protocol, the same spatial occupation must be established before recombination without revealing the frequency assignment, for example through heralded state preparation. 

During storage, the branch with the bin~1 photon in arm $m$ acquires the phase $Q_c-\delta_m$, where $Q_c=Q_{02}+Q_{12}+Q_{22}$. Every branch contains the same $Q_c$, so it drops out when the retrieved photons interfere in a detection tritter.

To see the physical origin of this cancellation, consider an additional phase $q_m$ acquired by a photon in arm $m$, irrespective of its frequency. Since every branch contains exactly one photon in each arm, all three alternatives acquire the same total phase $q_0+q_1+q_2$. The phases $q_m$ may differ from one arm to another without changing the relative phases of the superposition. The gravitational signal, on the other hand, survives because the frequency difference between the two local control fields varies with height due to gravitational redshift. The relative phase therefore depends on the frequency difference $\omega_c$ rather than on the mean optical frequency $\bar{\Omega}$.

\begin{figure*}[!tbp]
\centering
\includegraphics[width=0.49\textwidth]{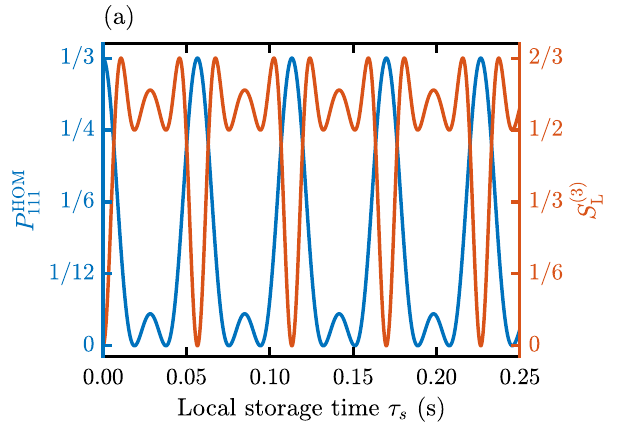}
\hfill
\includegraphics[width=0.49\textwidth]{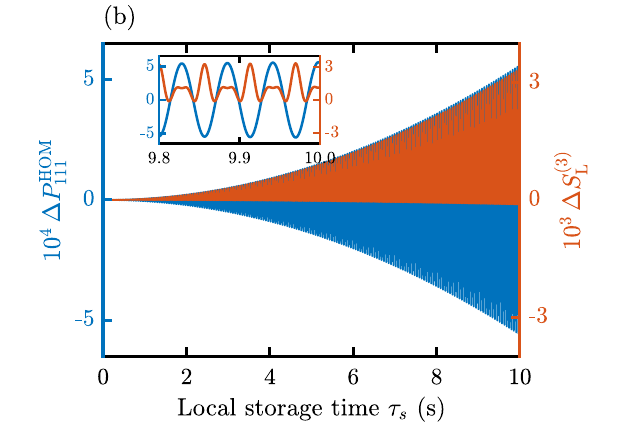}
\caption{Three-photon coincidence probability and linear entropy of the reduced spatial state for total height $H=2d=1000$~m, wavelengths of $1550$~nm and $580$~nm, and $\psi_1=\psi_2=0$. (a) Threefold coincidence probability $P_{111}^{\HOM}$ (left axis) and three-photon linear entropy $S_{\mathrm L}^{(3)}$ (right axis) as functions of the local proper storage time $\tau_s$. (b) Curvature contributions $\Delta P_{111}^{\HOM}$ and $\Delta S_{\mathrm L}^{(3)}$ obtained by subtracting the respective quantities for $\chi=0$ at fixed $\kappa_\Earth$. The inset resolves the oscillations near $\tau_s=10$~s.}
\label{fig:hom}
\end{figure*}
 The probability to obtain one photon at each output port becomes (see derivation in Appendix~\ref{app:homtritter})
\begin{equation}
P_{111}^{\rm HOM}
=\frac{1}{27}\left|
e^{-i\delta_0}+e^{i(\psi_1-\delta_1)}+e^{i(\psi_2-\delta_2)}
\right|^2.
\end{equation}
It depends on the inter-bin phases $\delta_m$, so phases common to the two frequencies in an arm cancel without adjusting a carrier fringe. In particular, the three-photon interference signal retains its sensitivity to curvature without the carrier oscillations associated with the mean optical frequency $\bar{\Omega}$. Noise that changes the relative bin phase remains relevant. 

For the specific case of equal preparation phases, using Eq.~\eqref{eq:hom111}, we obtain
\begin{equation}
P_{111}^{\HOM}=\frac{3+4\cos a\cos b+2\cos(2a)}{27}.
\end{equation}
where 
\begin{equation}
 a=\frac{\delta_2-\delta_0}{2},\qquad
 b=\frac{\delta_2-2\delta_1+\delta_0}{2}.
\label{eq:appG-adjacent-phases}
\end{equation}
Considering the same setup as in Sec.~\ref{sec:gravity} of $\Lambda$-systems and phase
coherent write and read pulses derived from the same local control field, Eq.~\eqref{eq:calibratedQ} gives
\begin{equation}
 a=\frac{\omega_c\tau_s}{2}\Delta_{02},\qquad
 b=\frac{\omega_c\tau_s}{2}(\Delta_{12}-\Delta_{01}).
\label{eq:appG-adjacent-phases-lambda}
\end{equation}
For the symmetric three-arm case, $x_0=-d$, $x_1=0$ and $x_2=d$,  $b=\omega_c\tau_s d^2\mathcal C_d/2$. Within the second-order approximation of the inverse red-shift factor, $a=\omega_c\tau_s\kappa d$ and $b=\omega_c\tau_s\chi d^2/2$. 

In contrast to the single-photon case, we can give a direct mathematical relation between the observable interference pattern $P_{111}^{\rm HOM}$ and the linear entropy of the reduced spatial state quantifying the entanglement of the spatial and frequency degrees of freedom of the three-photon system (see derivation in Appendix~\ref{app:threephotonentropy})
\begin{equation}\label{eq:}
    S_{\rm L}^{(3)}=1-(3P_{111}^{\HOM})^2-\frac{(1-3P_{111}^{\HOM})^2}{2}.
\end{equation}
Note that, while the entanglement between the spatial and frequency degrees of freedom evolves during storage, the entanglement between any one memory arm and the remaining two is conserved, since the accumulated phases correspond to local unitary transformations with respect to this bipartition.

Figure~\ref{fig:hom}(a) shows the threefold coincidence probability $P_{111}^{\HOM}$ and the corresponding linear entropy $S_{\mathrm L}^{(3)}$ for the symmetric three-arm case and the parameters introduced in Sec.~\ref{sec:earth}. Figure~\ref{fig:hom}(b) isolates the curvature contribution by subtracting the corresponding quantities obtained for $\chi=0$ at fixed $\kappa_\Earth$. For equal preparation phases, both quantities are even in $\chi$ within the quadratic redshift model. Over ten seconds of storage, curvature changes the linear entropy by up to approximately $3.3\times10^{-3}$. The oscillations are governed by $\omega_c$ rather than the mean optical frequency $\bar\Omega$. The cancellation of phases common to both frequency components relaxes the requirements on optical path stability and makes it particularly interesting to consider larger height differences, potentially extending the scheme to quantum memory networks involving ground stations and satellites. 

For an equatorial ground station and a memory node in geostationary orbit (GSO), the ratio between the magnitudes of the centrifugal and gravitational contributions to the redshift follows from the effective potential $W(\boldsymbol{x})$ introduced in Sec.~\ref{sec:architecture} as

\begin{equation}
\begin{aligned}
\frac{|\Delta z_{\mathrm{rot}}|}{\Delta z_{\mathrm{grav}}}
&=\frac{\omega_\Earth^2(R_{\mathrm{GSO}}^2-R_\Earth^2)}
{2GM(1/R_\Earth-1/R_{\mathrm{GSO}})}\\
&=\frac{R_\Earth}{2R_{\mathrm{GSO}}}
\left(1+\frac{R_\Earth}{R_{\mathrm{GSO}}}\right)
\simeq 0.087,
\end{aligned}
\end{equation}
where $\omega_\Earth$ is Earth's angular rotation frequency and we have used the geostationary orbit condition $\omega_\Earth^2R_{\mathrm{GSO}}^3=GM$, with $R_{\mathrm{GSO}}\simeq42164$~km measured from Earth's centre. The centrifugal contribution thus reduces the ground-to-GSO redshift by approximately $9\%$. For such separations, the accumulated phases must be evaluated using the full effective potential rather than its local quadratic expansion. Related space-based tests using quantum optical interferometry are discussed in Ref.~\cite{Mohageg2025}.

\section{Discussion}
\label{sec:discussion}

Although our formalism allows for an arbitrary number of quantum memory pairs, three equally spaced pairs are already sufficient to isolate the contribution of spacetime curvature to the interference signal. The phase contributions due to gravitational and kinematic time dilation increase linearly with the storage duration and can therefore be distinguished from constant phase offsets by varying $\tau_s$. Phase fluctuations common to both frequency components within an arm shift the carrier fringes in the single-photon interferometer. The three-photon protocol eliminates these carrier oscillations associated with the mean optical frequency $\bar{\Omega}$, while both protocols remain sensitive to fluctuations in the differential control phases entering $\delta_m$. A constant error in the frequency difference between the local control lasers also produces a phase proportional to the storage duration and may therefore mimic the relativistic signal. Such frequency errors must be characterized independently.

Our protocols are closely related to the distributed atomic clock schemes of Refs.~\cite{Borregaard2025,Covey2025}. In particular, the Fourier basis readout of the three-node atomic state in Ref.~\cite{Covey2025} has the same mathematical structure as Eq.~\eqref{eq:pairwiseP} for $n=3$. A connection can also be made to our three-photon protocol, since both schemes encode spatially dependent phases in a superposition of three alternatives and read out these phases through a Fourier transformation. In our case, the transformation is implemented by an optical tritter, and the resulting threefold coincidence probability gives access to the entanglement between the spatial and frequency degrees of freedom.

Furthermore, as proposed for distributed atomic clocks in Ref.~\cite{Covey2025}, our three-arm interferometer could also be used to test Born's rule in curved spacetime  following the approach introduced in \cite{Sorkin1994quantum}. Let $P_j(S)$ denote the probability of detection at output port $j$ per incident photon when only the memory arms in the subset $S$ contribute. For $n=3$, this probability is obtained from Eq.~\eqref{eq:pairwiseP} by replacing the first term with $|S|/9$, where $|S|$ is the cardinality of the set $S$, and restricting the sum to $m,m'\in S$. When all arms are blocked, $P_j(\varnothing)=0$ in the ideal case. The third-order interference quantity is then given by
\begin{equation}
\begin{aligned}
I_{3,j}={}&P_j(012)-P_j(01)-P_j(02)-P_j(12)\\
&+P_j(0)+P_j(1)+P_j(2)-P_j(\varnothing).
\end{aligned}
\end{equation}
The first term in each $P_j$ corresponds to a single-arm contribution. These appear twice with a negative sign and twice with a positive sign such that they add up to zero. Additional contributions to $I_{3,j}$ arise only from the terms $P_j(S)$ with $|S|>1$. The additional contribution from each $P_j(mm')$ is an interference term between the arms $m$ and $m'$. Since quantum mechanics predicts the decomposition of $P_j(012)$ into three two-arm interference terms, all contributions to $I_{3,j}$ cancel such that it vanishes identically irrespective of the gravitational redshift profile and storage duration.
Experimentally, the different subsets can be selected by blocking individual arms after retrieval and before recombination, while leaving the amplitudes and phases of the remaining arms unchanged. Repeating these measurements for different storage durations allows us to test whether $I_{3,j}$ remains zero as the gravitationally induced phases evolve. Details of the measurement configurations and the cancellation of the interference terms are given in Appendix~\ref{app:bornrule}.

The storage durations considered here are motivated by advances in quantum memories based on cold atomic ensembles and rare-earth-ion-doped crystals. Light storage with a lifetime of $16$~s and atom--photon entanglement surviving one second of storage have been demonstrated with cold atomic ensembles~\cite{Dudin2013,Wang2021AtomPhoton}. In rare-earth-ion-doped crystals, spin coherence times exceed one second in erbium at telecommunications wavelengths~\cite{Rancic2018} and ten hours in europium~\cite{Wang2025LongCoherence}. Recent experiments with europium-doped crystals at $580$~nm have demonstrated time-bin qubit storage for $5.6$~s with a fidelity of $(88.0\pm2.1)\%$ and storage of light at the single-photon level for up to $42$~s~\cite{Lv2025}.

Photon number provides a further way to increase the accumulated phase. The two-arm protocol of Ref.~\cite{Gundogan2026Clock} uses $2N$ photons in a superposition of exchanged frequency assignments, with $N$ photons in each arm, giving a relative phase $N\omega_c(\tau_U-\tau_L)$. The fusion protocol proposed in Ref.~\cite{Gundogan2026Fusion} offers a way to assemble these states from independently heralded photon pairs. At each loading step, conditioning on vacuum in the monitored dump ports transfers a new pair into the modes occupied by the stored pairs. With the same complex loading response for both assignments, the programmed pair phases cancel intermediate frequency occupations, leaving the two desired assignments. The $2N$-photon family occupies two spatial arms; preparing the three-arm state in Eq.~\eqref{eq:hominput} additionally requires coherent control over which arm carries the different frequency.

\section{Conclusion}
\label{sec:conclusion}

Quantum memories provide a route to probing not only gravitational time dilation, but also how it varies across a spatially distributed quantum system. By coherently storing a photon in a superposition of two frequencies across three equally spaced memory nodes, our protocol isolates the second spatial difference of the gravitational redshift profile.

Our near-Earth analysis establishes a concrete experimental setting for accessing this effect. Long-lived quantum memories and spatial separations on the order of $1$~km bring the required architecture within the reach of existing and emerging quantum technologies. A complementary three-photon protocol preserves the curvature information while eliminating the carrier oscillations associated with the mean optical frequency $\bar\Omega$ and the sensitivity to phase fluctuations common to both frequency components within each arm.
The multiport architecture also opens the possibility of testing Born's rule in curved spacetime. Together, these results provide a route to investigating how spacetime curvature affects quantum coherence and entanglement in spatially distributed quantum systems.

\begin{acknowledgments}
M.G. acknowledges support from the Einstein Foundation Berlin (Independent Researcher Grant), from DLR through funds provided by the German Federal Ministry of Research, Technology and Space (BMFTR; OPTIMUS PRIME, grant no. 50SI2655A), and from QuantERA (AL FreSQO), funded by BMFTR (grant no. 16KIS2827) and co-funded by the European Commission. D.R. acknowledges support from the Federal Ministry of Education and Research of Germany in the project “Open6GHub” (grant number: 16KISK016) and the Deutsche Forschungsgemeinschaft (DFG, German Research Foundation) under Germany’s Excellence Strategy – EXC-2123 QuantumFrontiers – 390837967.  The original concept, scientific objectives, and design of this study were developed by the authors. OpenAI's ChatGPT and Codex were used to assist with mathematical derivations, numerical implementations, and manuscript preparation. The authors independently reviewed and verified the results and take full responsibility for the scientific content of this work.

\end{acknowledgments}

\appendix

\section{Fourier multiport conventions}
\label{app:fouriermultiports}

Writing $\omega_n=\ee^{2\pi\ii/n}$, the Fourier matrix has elements $(F_n)_{jm}=\omega_n^{jm}/\sqrt n$. Its unitarity follows from
\begin{equation}
(F_n^\dagger F_n)_{k\ell}=\frac1n\sum_{m=0}^{n-1}\omega_n^{m(\ell-k)}=\delta_{k\ell}.
\label{eq:fourierunitarity}
\end{equation}
The convention used here gives
\begin{equation}
F_2=\frac1{\sqrt2}\begin{pmatrix}1&1\\1&-1\end{pmatrix},
\qquad
F_3=\frac1{\sqrt3}\begin{pmatrix}1&1&1\\1&\omega&\omega^2\\1&\omega^2&\omega\end{pmatrix},
\label{eq:fourierexamples}
\end{equation}
where $\omega=\ee^{2\pi\ii/3}$. A beam splitter written as
\begin{equation}
B_{50:50}=\frac1{\sqrt2}\begin{pmatrix}1&\ii\\\ii&1\end{pmatrix}
=\operatorname{diag}(1,\ii)F_2\operatorname{diag}(1,\ii)
\label{eq:beamconvention}
\end{equation}
differs by phases on its input and output modes. The same freedom applies to the tritter~\cite{Zukowski1997,Spagnolo2013} and is accounted for by the arm phases in the interferometer.

\section{Memory write and read operations}
\label{app:heisenbergswaps}

For one arm and frequency bin, the write interaction is a beam-splitter rotation between the optical mode $\hat b$ and collective excitation $\hat S$~\cite{Hammerer2010,Choi2011},
\begin{equation}
\hat W(\theta)=\ee^{\theta G_w},
\qquad G_w=\ee^{-\ii\phi^w}\hat b^\dagger\hat S-\ee^{\ii\phi^w}\hat S^\dagger\hat b.
\label{eq:writeunitary}
\end{equation}
The operator convention is $\hat O\mapsto\hat W^\dagger\hat O\hat W$. With $\hat b(\theta)=\hat W^\dagger\hat b\hat W$ and $\hat S(\theta)=\hat W^\dagger\hat S\hat W$, the bosonic commutators give
\begin{equation}
\frac{\dd}{\dd\theta}\begin{pmatrix}\hat b(\theta)\\\hat S(\theta)\end{pmatrix}
=\begin{pmatrix}0&\ee^{-\ii\phi^w}\\-\ee^{\ii\phi^w}&0\end{pmatrix}
\begin{pmatrix}\hat b(\theta)\\\hat S(\theta)\end{pmatrix}.
\label{eq:swapsystem}
\end{equation}
The solution is
\begin{align}
\hat W^\dagger\hat b\hat W&=\hat b\cos\theta+\ee^{-\ii\phi^w}\hat S\sin\theta,\\
\hat W^\dagger\hat S\hat W&=\hat S\cos\theta-\ee^{\ii\phi^w}\hat b\sin\theta,
\label{eq:swapoperators}
\end{align}
so complete transfer at $\theta=\pi/2$ maps the creation operator as
\begin{equation}
\hat b^\dagger\longrightarrow\ee^{\ii\phi^w}\hat S^\dagger.
\label{eq:writeswapfull}
\end{equation}

For storage, $\hat H_s=\hbar\nu\hat S^\dagger\hat S$ and $\hat U_s(\tau)=\exp(-\ii\nu\tau\hat S^\dagger\hat S)$ yield
\begin{equation}
\hat U_s^\dagger(\tau)\hat S^\dagger\hat U_s(\tau)=\ee^{\ii\nu\tau}\hat S^\dagger.
\label{eq:storagephase}
\end{equation}
The read operation is
\begin{equation}
\hat R(\theta)=\ee^{\theta G_r},
\qquad G_r=\ee^{\ii\phi^r}\hat S^\dagger\hat c-\ee^{-\ii\phi^r}\hat c^\dagger\hat S,
\label{eq:readunitary}
\end{equation}
which gives
\begin{equation}
\hat R^\dagger\hat S^\dagger\hat R=\hat S^\dagger\cos\theta+\ee^{-\ii\phi^r}\hat c^\dagger\sin\theta.
\label{eq:readswap}
\end{equation}
At full transfer, the three stages combine to $\hat b^\dagger\mapsto\ee^{\ii(\phi^w-\phi^r+\nu\tau)}\hat c^\dagger$, as used in Eq.~\eqref{eq:phasechain}.

\section{Detection and the pairwise probability formula}
\label{app:measurements}
\label{app:pairwiseprobability}

Using $\ket{1_{j,\alpha}}=\hat d_{j,\alpha}^\dagger\ket{\vac}$, a frequency-unresolved measurement at port $j$ is represented by
\begin{equation}
\Pi_j=\sum_{\alpha=1}^2\ket{1_{j,\alpha}}\bra{1_{j,\alpha}}.
\label{eq:unresolvedPOVM}
\end{equation}
The probability of detecting a photon at port $j$ irrespective of its frequency is $P_j=\bra{\Psi_{\mathrm{out}}}\Pi_j\ket{\Psi_{\mathrm{out}}}$, which gives Eq.~\eqref{eq:unresolvedP}. To access the relative phase between the two frequency bins, we consider projections onto
\begin{equation}
\ket{1_{j,\pm}(\vartheta_j)}=\frac1{\sqrt2}
\left(\ket{1_{j,1}}\pm\ee^{\ii\vartheta_j}\ket{1_{j,2}}\right),
\label{eq:coherentbasis}
\end{equation}
with probabilities
\begin{equation}
\begin{aligned}
P_j^{(\pm)}=\frac14\Bigl(&|A_j^{(1)}|^2+|A_j^{(2)}|^2\\
&\pm2\operatorname{Re}[\ee^{\ii(\varphi_{\mathrm{in}}-\vartheta_j)}A_j^{(2)}A_j^{(1)*}]\Bigr).
\end{aligned}
\label{eq:coherentprob}
\end{equation}
In this basis, the amplitudes from the two frequency bins interfere, making the detection probabilities sensitive to the initial clock phase.

For the path interference, expanding Eq.~\eqref{eq:branchamplitudes} gives
\begin{equation}
\begin{aligned}
|A_j^{(\alpha)}|^2=\frac1{n^2}\sum_{m,m'=0}^{n-1}
&\ee^{\ii(Q_{m\alpha}-Q_{m'\alpha}+\varphi_m-\varphi_{m'})}\\
&\times\ee^{-2\pi\ii j(m-m')/n}.
\end{aligned}
\label{eq:pairdouble}
\end{equation}
Separating $m=m'$ and combining each off diagonal term with its complex conjugate yields
\begin{equation}
|A_j^{(\alpha)}|^2=\frac1n+\frac2{n^2}\sum_{m<m'}
\cos\!\left[Q_{m'\alpha}-Q_{m\alpha}-\eta_{j,mm'}^{(\varphi)}\right].
\label{eq:pairsingle}
\end{equation}
Averaging this expression over the two bins produces Eq.~\eqref{eq:pairwiseP}.

\section{Three-photon detection patterns}
\label{app:homtritter}

\begin{figure}[!tbp]
\centering
\includegraphics[width=\columnwidth]{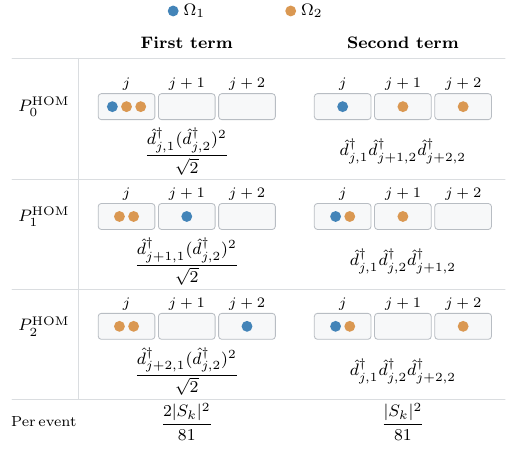}
\caption{Three classes of detection events defined in Eqs.~\eqref{eq:sector0}--\eqref{eq:sector2}. Blue and orange circles represent photons in frequency bins~1 and~2, respectively. The index $k=0,1,2$ labels the detection class, while each configuration is repeated for output ports $j=0,1,2$, with all port indices understood modulo three. The bottom row gives the probability of each individual detection event in class $k$.}\label{fig:homclasses}
\end{figure}

Denoting by $\hat b_{m,\alpha}^\dagger$ the creation operator for a photon in arm $m$ and frequency bin $\alpha$, we can write the state in Eq.~\eqref{eq:hominput} as
\begin{equation}
\begin{aligned}
\ket{\Psi^{(3)}_{\HOM}}=\frac1{\sqrt3}\Bigl(&
\hat b_{0,1}^\dagger\hat b_{1,2}^\dagger\hat b_{2,2}^\dagger
+\ee^{\ii\psi_1}\hat b_{0,2}^\dagger\hat b_{1,1}^\dagger\hat b_{2,2}^\dagger\\
&+\ee^{\ii\psi_2}\hat b_{0,2}^\dagger\hat b_{1,2}^\dagger\hat b_{2,1}^\dagger\Bigr)\ket{\vac}.
\end{aligned}
\label{eq:homcreation}
\end{equation}

Applying the mapping defined in Eq.~\eqref{eq:phasechain} to each mode, we obtain the total branch phases immediately before the tritter,
\begin{equation}
\begin{aligned}
\Theta_0&=Q_{01}+Q_{12}+Q_{22},\\
\Theta_1&=\psi_1+Q_{02}+Q_{11}+Q_{22},\\
\Theta_2&=\psi_2+Q_{02}+Q_{12}+Q_{21}.
\end{aligned}
\label{eq:hombranchphases}
\end{equation}
The detection tritter acts as
\begin{equation}
\hat c_{m,\alpha}^\dagger\longrightarrow
\frac1{\sqrt3}\sum_{j=0}^2\omega^{-jm}\hat d_{j,\alpha}^\dagger,
\qquad\omega=\ee^{2\pi\ii/3}.
\label{eq:homtrittermap}
\end{equation}
The three frequency assignments in the retrieved state contribute coherently to each detection amplitude. Their contributions can be combined into the Fourier sums\begin{equation}
S_k=\ee^{\ii\Theta_0}+\omega^{-k}\ee^{\ii\Theta_1}+\omega^{-2k}\ee^{\ii\Theta_2},\qquad k=0,1,2.
\label{eq:homfouriersums}
\end{equation}

Each detection pattern specifies the photon occupation numbers of the output modes. For a normalized output Fock state $\hat B^\dagger\ket{\vac}$, we define the corresponding probability amplitude as
\begin{equation*}
\mathcal A[\hat B^\dagger]=\bra{\vac}\hat B\ket{\Psi_{\rm out}^{(3)}},
\end{equation*}
where $\ket{\Psi_{\rm out}^{(3)}}$ is the three-photon state after the tritter. The probability of observing this outcome is $|\mathcal A[\hat B^\dagger]|^2$. Let $r$ be the output port of the photon in frequency bin~1 and $s$ and $t$ the output ports of the two photons in frequency bin~2. Expanding the three-photon state using the tritter transformation in Eq.~\eqref{eq:homtrittermap}, we obtain
\begin{equation*}
\begin{aligned}
\mathcal A\left[\frac{\hat d_{r,1}^\dagger(\hat d_{s,2}^\dagger)^2}{\sqrt2}\right]&=\frac{\sqrt2 S_k}{9},\quad s=t,\\
\mathcal A[\hat d_{r,1}^\dagger\hat d_{s,2}^\dagger\hat d_{t,2}^\dagger]&=-\frac{S_k}{9},\quad s\neq t,
\end{aligned}
\end{equation*}
where $k=(r+s+t)\bmod 3$. The factor $1/9$ comes from the normalization of the input state and the three tritter matrix elements. For $s=t$, the two identical photons occupy the same output mode, giving the factor $\sqrt2$. For $s\neq t$, the two possible permutations of these photons give the factor $\omega^{s-t}+\omega^{t-s}=-1$. Taking the absolute squares of the amplitudes and grouping the detection patterns as illustrated in Fig.~\ref{fig:homclasses}, we obtain

\begin{align}
P_0^{\HOM}&=\sum_{j=0}^2\Biggl(
\left|\mathcal A\!\left[\frac{\hat d_{j,1}^\dagger(\hat d_{j,2}^\dagger)^2}{\sqrt2}\right]\right|^2\nonumber\\
&\hspace{2.0em}+\left|\mathcal A[\hat d_{j,1}^\dagger\hat d_{j+1,2}^\dagger\hat d_{j+2,2}^\dagger]\right|^2\Biggr),
\label{eq:sector0}\\
P_1^{\HOM}&=\sum_{j=0}^2\Biggl(
\left|\mathcal A\!\left[\frac{\hat d_{j+1,1}^\dagger(\hat d_{j,2}^\dagger)^2}{\sqrt2}\right]\right|^2\nonumber\\
&\hspace{2.0em}+\left|\mathcal A[\hat d_{j,1}^\dagger\hat d_{j,2}^\dagger\hat d_{j+1,2}^\dagger]\right|^2\Biggr),
\label{eq:sector1}\\
P_2^{\HOM}&=\sum_{j=0}^2\Biggl(
\left|\mathcal A\!\left[\frac{\hat d_{j+2,1}^\dagger(\hat d_{j,2}^\dagger)^2}{\sqrt2}\right]\right|^2\nonumber\\
&\hspace{2.0em}+\left|\mathcal A[\hat d_{j,1}^\dagger\hat d_{j,2}^\dagger\hat d_{j+2,2}^\dagger]\right|^2\Biggr).
\label{eq:sector2}
\end{align}
The detection patterns belonging to the three classes are illustrated in Fig.~\ref{fig:homclasses}. Output indices are understood modulo three. Each class contains three detection patterns with $s=t$ and three with $s\neq t$. Summing their respective probabilities, $2|S_k|^2/81$ and $|S_k|^2/81$, gives
\begin{equation}
P_k^{\HOM}=\frac19|S_k|^2,\qquad \sum_{k=0}^2P_k^{\HOM}=1.
\label{eq:homsectors}
\end{equation}
With $Q_c=Q_{02}+Q_{12}+Q_{22}$, $\psi_0=0$ and $\delta_m=Q_{m2}-Q_{m1}$ as defined in Eq.~\eqref{eq:deltam}, the branch phases satisfy $\Theta_m=Q_c+\psi_m-\delta_m$. The common phase $Q_c$ drops out of $|S_k|^2$.

The three frequency assignments with one photon in each output form a subset of the first class. Each of these assignments has probability $|S_0|^2/81$, so their combined probability is

\begin{equation}
\begin{aligned}
P_{111}^{\HOM}&=\frac1{27}\left|\ee^{-\ii\delta_0}+\ee^{\ii(\psi_1-\delta_1)}
+\ee^{\ii(\psi_2-\delta_2)}\right|^2\\
&=\frac13P_0^{\HOM}.
\end{aligned}
\label{eq:hom111}
\end{equation}

This coincidence alone removes the common optical phase, although it uses only part of the full detection record.

\section{Three-photon linear entropy}
\label{app:threephotonentropy}

We calculate the entanglement between the spatial and frequency degrees of freedom immediately after retrieval, before the tritter. Since the tritter acts identically on both frequency bins, it implements a unitary transformation on the spatial degrees of freedom alone and leaves this entanglement unchanged. We express the retrieved three-photon state in first quantization and explicitly symmetrize it over the three photons.
\begin{equation}
\ket{\Psi_{\rm ret}^{(3)}}=\frac{1}{\sqrt{18}}\sum_{\pi\in\mathfrak{S}_3}\sum_{r=0}^2
\ee^{\ii\Theta_{\pi(r)}}\ket{\pi}_{\rm sp}\otimes\ket{f_r}_{\Omega},
\end{equation}
where $\mathfrak{S}_3$ is the set of six permutations of the indices $\{0,1,2\}$, $\ket{\pi}_{\rm sp}=\ket{\pi(0),\pi(1),\pi(2)}$ denotes the corresponding spatial state, and $\ket{f_r}_{\Omega}$ denotes the frequency state with particle index $r$ in bin~1 and the other two in bin~2. 
Tracing out the spatial degrees of freedom gives
\begin{equation}\label{eq:redfreqstate}
\rho_\Omega=\frac13
\begin{pmatrix}
1 & \gamma & \gamma\\
\gamma & 1 & \gamma\\
\gamma & \gamma & 1
\end{pmatrix}.
\end{equation}
As expected, the three frequency assignments occur with equal probability $1/3$. For any two distinct frequency assignments, the sum over spatial permutations includes every ordered pair of distinct memory indices once. Consequently, all off-diagonal elements have the same value $\gamma/3$, where
\begin{equation}
\gamma=\frac16\sum_{m\neq m'}\ee^{\ii(\Theta_m-\Theta_{m'})}
=\frac{|S_0|^2-3}{6}.
\end{equation}
Since the total three-photon state is pure, the entanglement between the spatial and frequency degrees of freedom can be quantified by the linear entropy of the reduced frequency state. From Eq.~\eqref{eq:redfreqstate}, we obtain
\begin{equation}
\operatorname{Tr}\rho_\Omega^2
=\sum_{r,s=0}^2|(\rho_\Omega)_{rs}|^2
=\frac{1+2\gamma^2}{3}.
\end{equation}
Since the initial state was pure, this is identical to the purity of the reduced spatial density matrix $\operatorname{Tr}\rho_{\rm sp}^2$. 
Using Eq.~\eqref{eq:hom111}, we thus find
\begin{equation}
\begin{aligned}
S_L^{(3)}
&=1-\operatorname{Tr}\rho_{\rm sp}^2 =\frac23(1-\gamma^2)\\
&=1-(3P_{111}^{\mathrm{HOM}})^2
-\frac{(1-3P_{111}^{\mathrm{HOM}})^2}{2}.
\end{aligned}
\end{equation}

\section{Global synchronization with locally referenced control lasers}
\label{app:globalsync}

As an alternative to the equal local proper storage times used in the main text, we consider a common clock that triggers the write and read pulses at all nodes. Each memory, including the two memories for different frequency bins at a given node, has its own control laser, stabilized to the respective local atomic transition. The master clock supplies only the timing signals that gate the local write and read control pulses, rather than a common optical frequency reference. Each control oscillator remains phase coherent between its write and read pulses.

\subsection{Local control frequencies and accumulated phase}

Since the single-photon interference signal is a sum of pairwise contributions, as shown in Eq.~\eqref{eq:pairwiseP}, it suffices to consider two stations to establish how the control frequencies affect each contribution. We therefore consider two equivalent stationary $\Lambda$ memories at the lower ($L$) and upper ($U$) stations, separated by a height $h$. Taking the proper time at the lower station as the coordinate time $t$, the lapse $N_j=\dd\tau_j/\dd t$ is the redshift factor $\Theta(\boldsymbol{x}_j)$ of the main text with this choice of reference. Near Earth's surface, $N_L=1$ and
\begin{equation}
N_U\simeq 1+\frac{gh}{c^2},\qquad \tau_j=N_jT,
\label{eq:NUappendix}
\end{equation}
where $T$ is the common coordinate storage interval and $\tau_j$ the elapsed proper storage time. For a photon emitted at the lower station with angular frequency $\Omega$, resonant with the local optical transition, the probe frequencies in the local frames are
\begin{equation}
p_L=\Omega,\qquad p_U=\frac{\Omega}{N_U}.
\label{eq:pUappendix}
\end{equation}
The gravitational redshift of the upper probe is $\epsilon_U=\Omega-p_U>0$. Let $C_j$ and $s_j$ denote the local control angular frequency and the ground--storage angular frequency splitting, respectively, corresponding to $\tilde{\Omega}_{m\alpha}^{(c)}$ and $\nu_{m\alpha}$ in the main text. We assume that the splitting is constant in time and identical in the local rest frames of both memories, so that $s_L=s_U=s$. The two-photon detuning is
\begin{equation}
\delta_j=p_j-C_j-s.
\label{eq:ramandetuning_globalsync}
\end{equation}

\begin{figure*}[t]
\centering
\begin{tikzpicture}[x=1cm,y=1cm,font=\small,>=Latex,
  level/.style={draw=black!85,line width=1pt},
  virtual/.style={draw=black!45,dashed,line width=.65pt},
  probe/.style={draw=teal!75!black,line width=1.25pt,-{Latex[length=2.1mm,width=1.5mm]}},
  control/.style={draw=orange!80!black,line width=1.25pt,{Latex[length=2.1mm,width=1.5mm]}-{Latex[length=2.1mm,width=1.5mm]}},
  bracket/.style={draw=black!65,line width=.65pt}]
  \foreach \shift/\panel/\title in {0/a/{Lower memory},5.05/b/{Upper: local lock},10.10/c/{Upper: retuned}}{
    \begin{scope}[xshift=\shift cm]
      \node[anchor=west,font=\small\bfseries,inner sep=0pt] at (.1,4.42) {(\panel) \title};
      \draw[level] (.72,.65)--(1.95,.65) (3.08,1.28)--(4.31,1.28) (1.35,3.55)--(3.69,3.55);
      \node[below=2pt] at (1.335,.65) {$\ket g$};
      \node[below=2pt] at (3.695,1.28) {$\ket s$};
      \node[above=2pt] at (2.52,3.55) {$\ket e$};
      \draw[black!35,densely dotted] (1.95,.65)--(2.48,.65) (2.48,1.28)--(3.08,1.28);
      \draw[bracket] (2.40,.65)--(2.56,.65) (2.48,.65)--(2.48,1.28) (2.40,1.28)--(2.56,1.28);
      \node[right=2pt] at (2.56,.96) {$s$};
    \end{scope}
  }
  \begin{scope}
    \draw[probe] (1.30,.65)--(1.97,3.55);
    \draw[control] (3.73,1.28)--(3.07,3.55);
    \node[text=teal!75!black,inner sep=0pt] at (1.18,-.07) {$p_L=\Omega$};
    \node[text=orange!80!black,inner sep=0pt] at (3.70,-.07) {$C_L=\Omega-s$};
    \node[align=center] at (2.52,-.62) {$\delta_L=0,\quad\phi_L=0$};
  \end{scope}
  \begin{scope}[xshift=5.05cm]
    \draw[virtual] (1.35,2.95)--(3.69,2.95);
    \draw[probe] (1.30,.65)--(1.97,2.95);
    \draw[control] (3.73,1.28)--(3.07,3.55);
    \draw[bracket] (2.42,2.95)--(2.58,2.95) (2.50,2.95)--(2.50,3.55) (2.42,3.55)--(2.58,3.55);
    \node[left=2pt] at (2.42,3.25) {$\epsilon_U$};
    \node[text=teal!75!black,inner sep=0pt] at (1.18,-.07) {$p_U=\Omega/N_U$};
    \node[text=orange!80!black,inner sep=0pt] at (3.70,-.07) {$C_U=\Omega-s$};
    \node[align=center] at (2.52,-.62) {$\delta_U=-\epsilon_U,\quad\phi_U=-\Omega\Delta\tau$};
  \end{scope}
  \begin{scope}[xshift=10.10cm]
    \draw[virtual] (1.35,2.95)--(3.69,2.95);
    \draw[probe] (1.30,.65)--(1.97,2.95);
    \draw[control] (3.73,1.28)--(3.07,2.95);
    \draw[bracket] (2.42,2.95)--(2.58,2.95) (2.50,2.95)--(2.50,3.55) (2.42,3.55)--(2.58,3.55);
    \node[right=2pt] at (2.58,3.25) {$\epsilon_U$};
    \node[text=teal!75!black,inner sep=0pt] at (1.18,-.07) {$p_U=\Omega/N_U$};
    \node[text=orange!80!black,inner sep=0pt] at (3.70,-.07) {$C_U=p_U-s$};
    \node[align=center] at (2.52,-.62) {$\delta_U=0,\quad\phi_U=0$};
  \end{scope}
  \draw[black!20] (5.0,-.90)--(5.0,4.65) (10.05,-.90)--(10.05,4.65);
\end{tikzpicture}
\caption{Local $\Lambda$ level structures for one frequency bin. (a) Probe and control resonant at the lower memory. (b) At the upper memory, the independently stabilized control remains resonant with its local atomic transition, leaving the two-photon detuning $-\epsilon_U$. (c) The control is retuned to the gravitationally redshifted probe to preserve exact two-photon resonance, as assumed in the local timing model of the main text. The phases $\phi_j$ shown in all three panels are evaluated for the common coordinate storage interval $T$ considered in this appendix, with $\Delta\tau=\tau_U-\tau_L$. The two-headed arrows denote the control transitions used for writing and reading. Energy separations and detunings are not to scale.}
\label{fig:globalsynclambda}
\end{figure*}
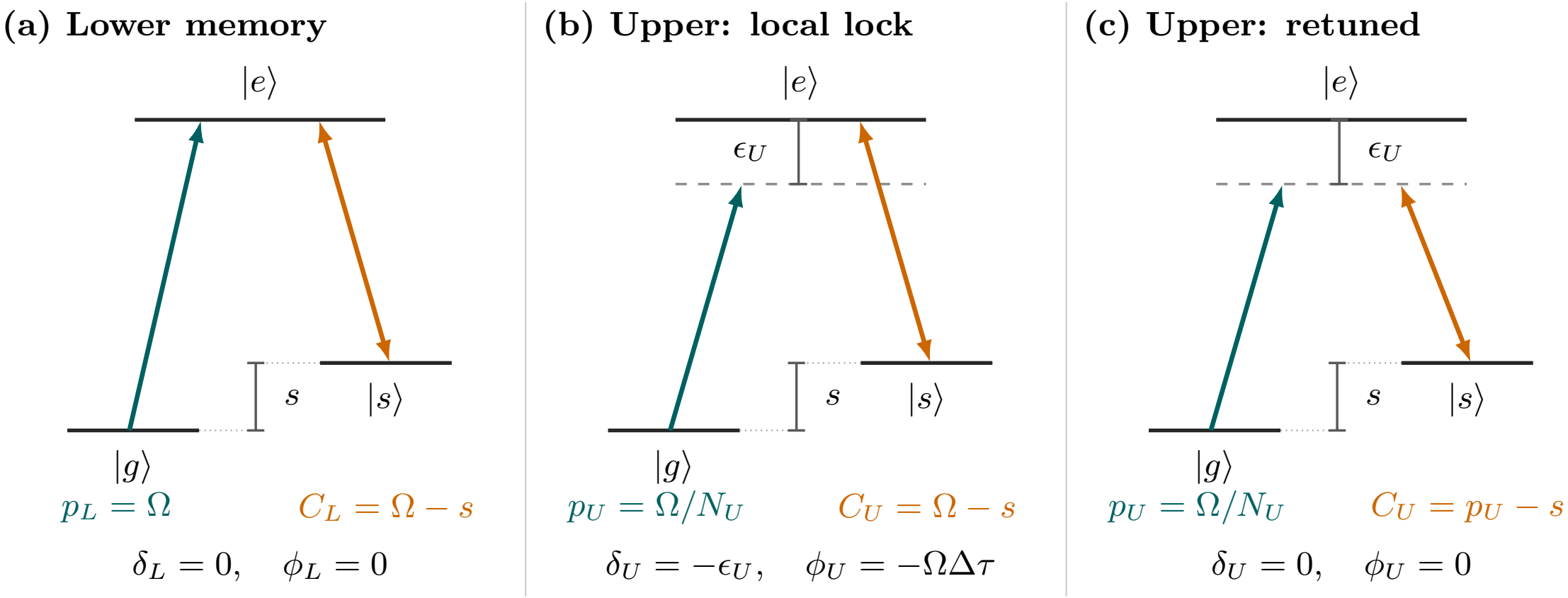

In the positive-frequency convention $\ee^{-\ii\omega t}$, the write, spin evolution and read phases add to $-(C_j+s)\tau_j$ for pulses derived from the same phase-continuous local oscillator. Relative to the incident carrier advanced to the read event, the memory phase is therefore
\begin{equation}
\begin{aligned}
\phi_j&=(\Omega-q_j)T=\delta_j\tau_j,\\
q_j&=N_j(C_j+s),
\end{aligned}
\label{eq:phimemappendix}
\end{equation}
where $q_j$ is the corresponding angular frequency with respect to $t$. At the lower memory, $C_L=\Omega-s$ and $\phi_L=0$. Figure~\ref{fig:globalsynclambda} compares two control frequency settings at the upper memory.

\paragraph{Control retuned to the incident probe.}
For exact two-photon resonance at the upper memory [Fig.~\ref{fig:globalsynclambda}(c)], $C_U+s=p_U=\Omega/N_U$. This is the control frequency condition assumed in the local timing model of the main text. For the common coordinate storage interval considered here, Eq.~\eqref{eq:phimemappendix} gives $q_U=q_L=\Omega$ and $\phi_U=0$: the smaller local optical frequency and the longer proper storage duration compensate exactly.

\paragraph{Control stabilized to the local transition.}
With equivalent memories and control lasers locked to their respective local transitions [Fig.~\ref{fig:globalsynclambda}(b)], we instead have
\begin{equation}
C_U+s=C_L+s=\Omega,\qquad \delta_U=-\epsilon_U.
\label{eq:localreferenceappendix}
\end{equation}
The phase becomes
\begin{equation}
\phi_U=-\Omega\Delta\tau,\qquad \Delta\tau=(N_U-1)T.
\label{eq:signalappendix}
\end{equation}
The proper-time dependence thus survives global synchronization when the local control frequencies are not retuned to the redshifted probe. Detuning-dependent phase accumulation during dark storage has been observed in electromagnetically induced transparency (EIT) memories~\cite{Chen2013EITPhase}.

\subsection{Retrieval and optical mode overlap}

For copropagating probe and control fields in EIT storage, the retrieved carrier can follow the local Raman resonance even when the input is slightly detuned~\cite{Karpa2009FrequencyMatching}. In this regime, $p_j^{\rm out}=C_j+s=p_j-\delta_j$. With locally stabilized controls, both memories consequently emit at the local angular frequency $\Omega$. At the common upper detector, the lower and upper photons have angular frequencies $\Omega/N_U$ and $\Omega$, respectively. With retuned controls, both arrive at $\Omega/N_U$.

To compare phases at the same detection event, let $v$ be the detector proper time relative to the arrival time of the common centre of the retrieved pulses at the detector. For fixed write events and propagation paths, the incident phase at writing and fixed transfer phases can be absorbed into the complex amplitude $a_j$. The detected mode for arm $j$ is then
\begin{equation}
E_j(v;T)=a_j u_j(v)\ee^{-\ii q_j(T+v/N_U)},
\label{eq:globalsyncfield}
\end{equation}
where $u_j(v)$ is its temporal envelope in detector proper-time units. After calibration of the fixed relative phases, the phase difference between the two arms is
\begin{equation}
\begin{aligned}
\Delta\phi(T,v)&=-(q_U-q_L)(T+v/N_U)\\
&=-\Omega\Delta\tau-\epsilon_U v
\end{aligned}
\label{eq:globalsyncdetectedphase}
\end{equation}
for locally stabilized controls, and zero for retuned controls. Frequency matching upon retrieval thus preserves the storage-dependent phase but introduces a relative phase evolution across the retrieved pulses.

For a two-frequency input, Eq.~\eqref{eq:globalsyncdetectedphase} applies to each bin $\alpha$. We assume equal storage and retrieval efficiencies and identical normalized temporal envelopes $u_\alpha(v)$ in the two arms within each frequency bin. Denoting the retrieved optical modes by $\ket{\psi_{L,\alpha}}$ and $\ket{\psi_{U,\alpha}}$, their overlap at the detector is
\begin{equation}
\begin{aligned}
\braket{\psi_{L,\alpha}}{\psi_{U,\alpha}}
&=\int\dd v\,|u_\alpha(v)|^2\ee^{\ii\Delta\phi_\alpha(T,v)}\\
&=\int\dd v\,|u_\alpha(v)|^2\ee^{-\ii\Omega_\alpha\Delta\tau-\ii\epsilon_\alpha v}\\
&\eqqcolon \ee^{-\ii\Omega_\alpha\Delta\tau}\beta_\alpha,
\end{aligned}
\label{eq:globalsyncmodeoverlap}
\end{equation}
where $\epsilon_\alpha=\Omega_\alpha(1-1/N_U)$.
For an equal superposition of the two frequency bins, the retrieved single-photon state is
\begin{equation}
\ket{\Psi}=\frac{1}{\sqrt2}\left(\ket L\ket{\chi_L}+\ket U\ket{\chi_U}\right),
\label{eq:globalsyncretrieved}
\end{equation}
with the frequency states
\begin{equation}
\ket{\chi_j}=\frac{1}{\sqrt2}\sum_{\alpha=1}^{2}\ket{\psi_{j,\alpha}}.
\label{eq:globalsyncfrequencystates}
\end{equation}
Tracing out the frequency degrees of freedom gives the reduced path state, in the basis $\{\ket L,\ket U\}$,
\begin{equation}
\rho_{\mathrm{path}}=\frac12
\begin{pmatrix}
1&G^*(T)\\
G(T)&1
\end{pmatrix},
\label{eq:globalsyncpathstate}
\end{equation}
where the path coherence is
\begin{equation}
\begin{aligned}
G(T)&=\braket{\chi_L}{\chi_U}\\
&=\frac12\sum_{\alpha,\alpha'=1}^{2}\braket{\psi_{L,\alpha'}}{\psi_{U,\alpha}}.
\end{aligned}
\label{eq:globalsyncpathcoherence}
\end{equation}
Now we use the fact that the two frequency bins are spectrally well separated, such that
\begin{equation}
\braket{\psi_{L,\alpha'}}{\psi_{U,\alpha}}\simeq 0\qquad\text{for }\alpha'\neq\alpha.
\label{eq:globalsyncseparatebins}
\end{equation}
Consequently,
\begin{equation}
\begin{aligned}
G(T)&\simeq\frac12\sum_{\alpha=1}^{2}\braket{\psi_{L,\alpha}}{\psi_{U,\alpha}}\\
&=\tfrac12\sum_{\alpha=1}^{2}\ee^{-\ii\Omega_\alpha\Delta\tau}\beta_\alpha.
\end{aligned}
\label{eq:globalsyncoverlap}
\end{equation}

The output probabilities for a balanced recombining beam splitter are $P_\pm=[1\pm\operatorname{Re}(\ee^{\ii\varphi}G)]/2$, with $\varphi$ an adjustable relative arm phase. For transform-limited Gaussian pulses of intensity spectral FWHM $B_\alpha$ in Hz at the detector,
\begin{equation}
\beta_\alpha=\exp\!\left[-\ln2\left(\frac{\epsilon_\alpha}{2\pi B_\alpha}\right)^2\right].
\label{eq:globalsyncgaussian}
\end{equation}
For wavelengths of 780~nm and 580~nm and $h=500$~m, the carrier mismatches are 21.0 and 28.2~Hz, respectively. For $B_1=B_2=100$~kHz, the corresponding reductions $1-\beta_\alpha$ are $3.05\times10^{-8}$ and $5.52\times10^{-8}$. The frequency mismatch therefore has a negligible effect on the interference contrast in this example. The fringe visibility, obtained by varying the relative arm phase $\varphi$ at fixed storage time, is $V=|G(T)|$. In the limit $\beta_\alpha\simeq1$, we find
\begin{equation}
\begin{aligned}
V&\simeq\left|\cos\left(\frac{\omega_c\Delta\tau}{2}\right)\right|,\\
S_L&=\frac{1-|G(T)|^2}{2}\simeq\frac12\sin^2\left(\frac{\omega_c\Delta\tau}{2}\right).
\end{aligned}
\label{eq:globalsyncvisibility}
\end{equation}
For the pure retrieved state, $S_L$ quantifies the entanglement between the path and the full optical mode, including its temporal envelope. If the temporal envelope is identical in both arms and both frequency bins, it factors out of the state and $S_L$ quantifies the entanglement between the path and the frequency-bin qubit alone.
\section{Connection to distributed atomic clocks}
\label{app:distributedclocks}

We now extend the arrangement of Fig.~\ref{fig:globalsynclambda}(b) to three pairs of memories, with a common coordinate storage interval $T$ and each control laser stabilized to its respective local atomic transition. For $\varphi_{\rm in}=0$, the first tritter and ideal coherent writing prepare the state
\begin{equation}
\ket{\Psi_{\rm mem}}=\frac{1}{\sqrt{6}}\sum_{m=0}^2\left(\ket{m,1}_{\rm mem}+\ket{m,2}_{\rm mem}\right),
\label{eq:globalsyncstoredstate}
\end{equation}
where $\ket{m,\alpha}_{\rm mem}$ denotes a single excitation in memory $\alpha$ at node $m$, with all other memories unexcited. This has the same logical structure as the distributed atomic clock state of Ref.~\cite{Covey2025} which is obtained from a W state $|W\rangle = (|agg\rangle + |gag\rangle + |gga\rangle)/\sqrt{3}$ of three atomic processor units of which each is moved to a different gravitational potential level and local rotations $|a\rangle \to (|a\rangle + |b\rangle)/\sqrt{2}$ are applied for initialization.
In our case, the clock is initialized in the frequency degree of freedom before distribution and storage.

For $\tau_m=N_mT$, Eq.~\eqref{eq:phimemappendix} gives $\phi_{m\alpha}=-\Omega_\alpha(\tau_m-T)$. Due to gravitational redshift, photons retrieved from different nodes within the same frequency bin arrive at a common detector with slightly different central optical frequencies. For a detector with lapse $N_D$, the corresponding angular frequency difference is
\begin{equation}
\epsilon_{mm',\alpha}
=\Omega_\alpha\frac{N_{m'}-N_m}{N_D}.
\end{equation}
The mode overlap $\beta_{mm',\alpha}$ is given by Eq.~\eqref{eq:globalsyncgaussian} with $\epsilon_\alpha$ replaced by $\epsilon_{mm',\alpha}$. For the wavelengths and bandwidth above, a total array height of 1~km gives $1-|\beta_{mm',\alpha}|\lesssim2.3\times10^{-7}$ for every pair of arms. Neglecting the resulting small reduction in optical mode overlap, the normalized state after successful retrieval with equal memory efficiencies is
\begin{equation}
\ket{\Psi(T)}\simeq\frac{1}{\sqrt3}\sum_{m=0}^2\ee^{-\ii\Omega_1\Delta\tau_m}\ket m\otimes\ket{c(\tau_m)},
\label{eq:globalsyncdistributedclock}
\end{equation}
where $\Delta\tau_m=\tau_m-\tau_0 =(N_m-N_0)T$ denotes the proper storage time difference relative to node $m=0$, chosen as the reference node, $\ket m$ labels the spatial mode and
\begin{equation}
\ket{c(\tau_m)}=\frac{\ket1+\ee^{-\ii\omega_c\Delta\tau_m}\ket2}{\sqrt2}.
\label{eq:globalsynclocalclock}
\end{equation}
The states $\ket{\alpha}$ denote the common retrieved optical mode within each frequency bin; common frequency phases and calibrated constant arm phases have been removed. The clock-state overlap is
\begin{equation}
\left|\braket{c(\tau_m)}{c(\tau_{m'})}\right|=\left|\cos\left[\frac{\omega_c(\tau_{m'}-\tau_m)}{2}\right]\right|.
\label{eq:globalsyncclockoverlap}
\end{equation}
The magnitude of the clock-state overlap has the same dependence on the proper-time difference as that entering the interference signal in Eq.~(6) of Ref.~\cite{Covey2025}, under the identification $\hbar|\omega_c|=|E_b-E_a|$, where $E_a$ and $E_b$ are the energies of the two atomic clock levels. In our implementation, the effective clock phase includes both the stored excitation and the control phase evolution, and the arm-dependent factor in Eq.~\eqref{eq:globalsyncdistributedclock} gives rise to different carrier oscillations in the optical readout.

For three equally spaced nodes at $-d$, $0$ and $d$, the second spatial difference of the clock phases $\theta_m=\omega_c\Delta\tau_m$ is
\begin{equation}
\begin{aligned}
\theta_2-2\theta_1+\theta_0&=\omega_c(\tau_2-2\tau_1+\tau_0)\\
&=\omega_c T[N(d)-2N(0)+N(-d)].
\end{aligned}
\label{eq:globalsynccurvature}
\end{equation}
The time derivative of this second spatial difference determines the splitting of the neighboring clock beat frequencies,
\begin{equation}
\begin{aligned}
\Delta\omega&=\frac{\partial}{\partial T}(\theta_2-2\theta_1+\theta_0)\\
&=\omega_c[N(d)-2N(0)+N(-d)].
\end{aligned}
\label{eq:globalsyncbeatsplitting}
\end{equation}
This is the same proper-time combination that gives rise to the curvature-induced frequency splitting in Eqs.~(7)--(10) of Ref.~\cite{Covey2025}. For equally spaced nodes, the contribution linear in height cancels, leaving $\Delta\omega=\omega_c N''(0)d^2+\mathcal O(d^4)$.

\section{Test of Born's rule with three memory arms}
\label{app:bornrule}

\subsection{Selection of the memory arms}

\begin{figure*}[t]
\centering
\resizebox{0.87\textwidth}{!}{%
\begin{tikzpicture}[x=1cm,y=1cm,>=Latex,font=\small,
  optical/.style={draw=black!65,line width=0.8pt},
  multiport/.style={draw=black!65,rounded corners=2pt,fill=blue!6,minimum width=0.82cm,minimum height=3.0cm,align=center},
  memory/.style={draw=teal!65!black,fill=teal!9,rounded corners=2pt,minimum width=2.25cm,minimum height=0.72cm,align=center},
  detector/.style={draw=black!65,fill=black!4,rounded corners=2pt,minimum width=0.68cm,minimum height=0.55cm},
  switchopen/.style={draw=teal!65!black,fill=teal!8,rounded corners=2pt,minimum width=0.65cm,minimum height=0.57cm},
  switchclosed/.style={draw=orange!85!black,fill=orange!12,rounded corners=2pt,minimum width=0.65cm,minimum height=0.57cm}]
  \node[multiport] (split) at (2.1,0) {$F_3$};
  \node[multiport] (recombine) at (8.5,0) {$F_3^\dagger$};
  \node[align=center] at (0.52,0.63) {One photon\\two freq. bins};
  \draw[optical,->] (0.2,0) -- (split.west);

\draw[red!55!orange!75!black,line width=1.0pt,
      smooth,samples=100,domain=-0.95:0.12]
  plot (\x,{-1.08+0.70*exp(-35*(\x+0.34)^2)});

\draw[blue!45!violet!65!black,line width=1.0pt,
      smooth,samples=100,domain=0.10:1.45]
  plot (\x,{-1.08+0.70*exp(-35*(\x-0.72)^2)});

  \node[font=\small] at (4.65,1.9) {Memory pairs};
  \node[font=\small] at (6.85,1.9) {Switches};
  \node[font=\small] at (8.5,1.9) {Readout};
  \node[font=\small] at (10.15,1.9) {Detectors};
  \foreach \m/\y/\height in {0/1.05/{-d},1/0/{0},2/-1.05/{d}} {
    \node[memory] (mem\m) at (4.65,\y) {Arm $\m$, $x=\height$\\$Q_{\m\alpha}$};
    \draw[optical] (split.east |- mem\m.west) -- (mem\m.west);
    \ifnum\m=1
      \node[switchclosed] (sw\m) at (6.85,\y) {};
      \draw[orange!85!black,line width=0.9pt] ($(sw\m.center)+(-0.15,-0.15)$) -- ($(sw\m.center)+(0.15,0.15)$) ($(sw\m.center)+(-0.15,0.15)$) -- ($(sw\m.center)+(0.15,-0.15)$);
      \draw[black!35,dashed,line width=0.8pt] (sw\m.east) -- (recombine.west |- sw\m.east);
    \else
      \node[switchopen] (sw\m) at (6.85,\y) {};
      \draw[teal!65!black,line width=1.1pt] ($(sw\m.center)+(-0.22,0)$) -- ($(sw\m.center)+(0.22,0)$);
      \draw[optical,teal!65!black,->] (sw\m.east) -- (recombine.west |- sw\m.east);
    \fi
    \draw[optical] (mem\m.east) -- (sw\m.west);
    \node[detector] (det\m) at (10.15,\y) {$D_{\m}$};
    \draw[optical,->] (recombine.east |- det\m.west) -- (det\m.west);
  }
  \node[font=\small,align=center] at (4.65,-1.85) {Storage\\$\tau_m=\tau_s$};
  \node[font=\small,align=center] at (6.85,-1.85) {$S=\{0,2\}$\\Arm 1 blocked};
  \node[font=\small,align=center] at (10.15,-1.85) {Record all\\three ports};
\end{tikzpicture}%
}
\caption{Selection of the open arms for a test of Born's rule using the single-photon quantum memory interferometer. In the example shown, arm~1 is blocked after retrieval, so that only arms~0 and~2 contribute to the recombination. Both frequency components in an arm are transmitted or blocked together. The adjustable phases $\varphi_m$ before recombination are held fixed across the different switch configurations.}
\label{fig:bornswitches}
\end{figure*}
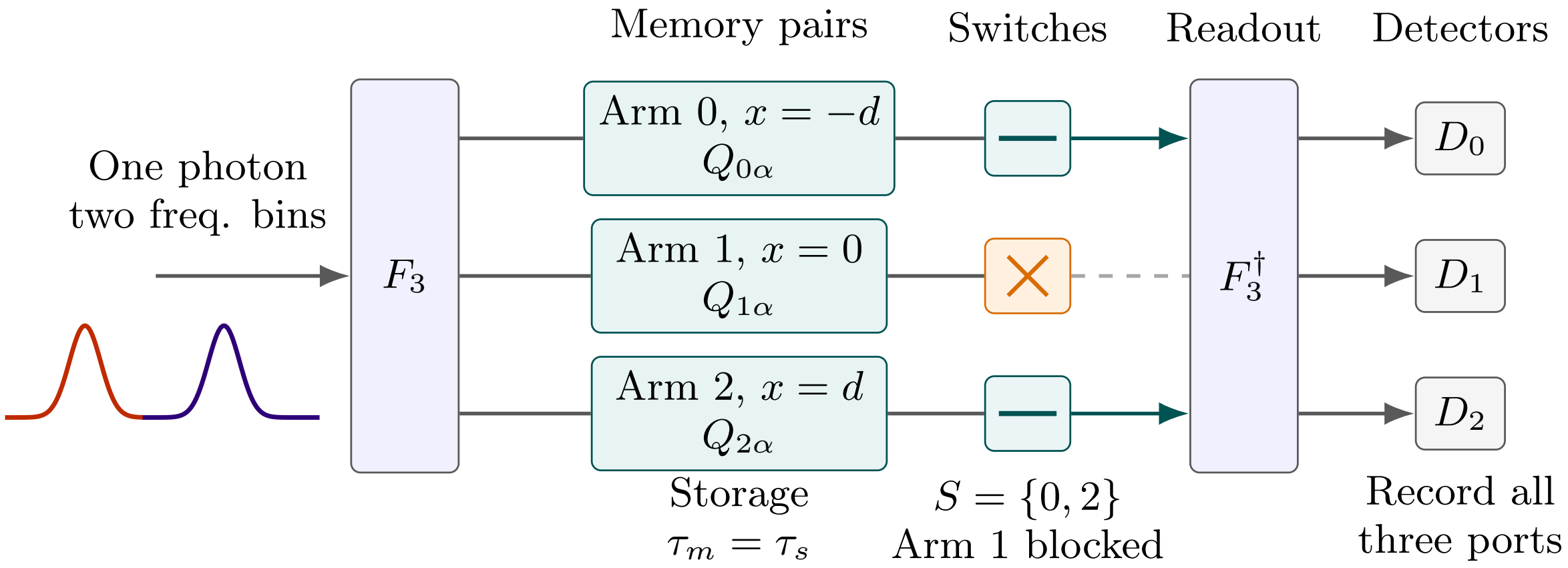

We consider the single-photon interferometer of Fig.~\ref{fig:architecture} with $n=3$. The photon is distributed among three pairs of memories and stored and retrieved as described in Sec.~\ref{sec:memory}. Optical switches placed after retrieval and before the recombination tritter allow us to block individual arms, as illustrated in Fig.~\ref{fig:bornswitches}. The switches act equally on both frequency components in each arm. The input state, storage duration, control fields, adjustable arm phases and recombination tritter are kept unchanged when selecting different subsets of arms. We assume that blocking one arm does not alter the amplitudes or phases of the fields in the other arms.

Let $S\subseteq\{0,1,2\}$ denote the subset of open arms. There are $2^3=8$ switch configurations: one with three arms open, three with two arms open, three with one arm open and one with all arms blocked. We measure the output probabilities $P_j(S)$ for each configuration, using the number of incident photons as the normalization in every case. In particular, we do not condition the probabilities on transmission through the open arms. The measurement with $S=\varnothing$ gives $P_j(\varnothing)=0$ for ideal detectors and switches; in an experiment it measures the residual detection background.

\subsection{Output probabilities with blocked arms}

For a given frequency component $\alpha$, restricting the sum in Eq.~\eqref{eq:branchamplitudes} to the open arms gives the output amplitude
\begin{equation}
 A_j^{(\alpha)}(S)=\frac13\sum_{m\in S}
 \ee^{\ii(Q_{m\alpha}+\varphi_m)-2\pi\ii jm/3}.
 \label{eq:bornsubsetamp}
\end{equation}
As in Eq.~\eqref{eq:unresolvedP}, the detection probabilities without frequency resolution follow from Born's rule,
\begin{equation}
 P_j(S)=\frac12\sum_{\alpha=1}^2|A_j^{(\alpha)}(S)|^2.
 \label{eq:bornsubsetprob}
\end{equation}
The prefactor $1/3$ in Eq.~\eqref{eq:bornsubsetamp} remains unchanged because the distribution and recombination tritters are the same in all eight configurations. Expanding Eq.~\eqref{eq:bornsubsetprob} as in Appendix~\ref{app:pairwiseprobability} gives
\begin{equation}
 P_j(S)=\sum_{m\in S}p_m+
 \sum_{\substack{m<m'\\m,m'\in S}}b_{mm'},
 \label{eq:bornpairwise}
\end{equation}
where, for a fixed output port $j$, $p_m=1/9$ and
\begin{equation}
  b_{mm'}=\frac29\mathcal V_{mm'}\cos\!\left[\bar Q_{m'}-\bar Q_m-\eta_{j,mm'}^{(\varphi)}\right].
\label{eq:bornpairterms}
\end{equation}
The quantities $p_m$ are the contributions from individual arms, whereas $b_{mm'}$ are the interference terms between pairs of arms. For example, $P_j(02)=p_0+p_2+b_{02}$, and $P_j(0)=p_0$. With all three arms open, Eq.~\eqref{eq:bornpairwise} reduces to Eq.~\eqref{eq:pairwiseP} for $n=3$. All dependence on the phases accumulated during storage is contained in the pairwise interference terms.

\subsection{Cancellation of the individual and pairwise terms}

The third-order interference quantity is formed from the eight measured probabilities with alternating signs according to the number of open arms,
\begin{equation}
 I_{3,j}=\sum_{S\subseteq\{0,1,2\}}(-1)^{3-|S|}P_j(S).
 \label{eq:borninclusion}
\end{equation}
For three arms, this gives
\begin{equation}
\begin{aligned}
I_{3,j}={}&P_j(012)-P_j(01)-P_j(02)-P_j(12)\\
&+P_j(0)+P_j(1)+P_j(2)-P_j(\varnothing).
\end{aligned}
\label{eq:bornexpanded}
\end{equation}
Table~\ref{tab:borncancellation} shows the contribution of every term in Eq.~\eqref{eq:bornpairwise} to this sum. For instance, the contribution $p_0$ occurs in $P_j(012)$, $P_j(01)$, $P_j(02)$ and $P_j(0)$. Their respective signs in Eq.~\eqref{eq:borninclusion} give $p_0-p_0-p_0+p_0=0$. The interference term $b_{01}$ occurs only in $P_j(012)$ and $P_j(01)$, giving $b_{01}-b_{01}=0$. The same cancellation holds for the other arms and pairs.

\begin{table}[t]
\centering
\caption{Contributions to $I_{3,j}$ from each switch configuration. The entries in the last six columns are the coefficients of the individual-arm terms $p_m$ and the pairwise interference terms $b_{mm'}$ in $I_{3,j}$. A dash indicates that the corresponding arm or pair is absent.}
\label{tab:borncancellation}
\setlength{\tabcolsep}{3.7pt}
\renewcommand{\arraystretch}{1.13}
\begin{tabular}{c r ccc ccc}
\hline\hline
$S$ & Sign & $p_0$ & $p_1$ & $p_2$ & $b_{01}$ & $b_{02}$ & $b_{12}$\\
\hline
$012$ & $+$ & $+1$ & $+1$ & $+1$ & $+1$ & $+1$ & $+1$\\
$01$  & $-$ & $-1$ & $-1$ & --   & $-1$ & --   & --  \\
$02$  & $-$ & $-1$ & --   & $-1$ & --   & $-1$ & --  \\
$12$  & $-$ & --   & $-1$ & $-1$ & --   & --   & $-1$\\
$0$   & $+$ & $+1$ & --   & --   & --   & --   & --  \\
$1$   & $+$ & --   & $+1$ & --   & --   & --   & --  \\
$2$   & $+$ & --   & --   & $+1$ & --   & --   & --  \\
$\varnothing$ & $-$ & -- & -- & -- & -- & -- & -- \\
\hline
Total & & $0$ & $0$ & $0$ & $0$ & $0$ & $0$\\
\hline\hline
\end{tabular}
\end{table}

In the ideal balanced interferometer, substituting Eq.~\eqref{eq:bornpairterms} into Eq.~\eqref{eq:borninclusion} therefore gives
\begin{equation}
\begin{aligned}
 I_{3,j}&=\frac{3-3\times2+3\times1}{9}\\
 &\quad+(b_{01}+b_{02}+b_{12})\\
 &\quad-b_{01}-b_{02}-b_{12}\\
 &=0.
\end{aligned}
\label{eq:bornnull}
\end{equation}
The cancellation is independent of the values of the individual-arm and pairwise terms. It thus holds for arbitrary storage durations and redshift profiles, as well as for unequal but fixed arm amplitudes. An additive background probability common to all eight configurations also cancels, since the sum of their weights is $1-3+3-1=0$.

The test can be repeated for different storage durations to probe Born's rule while the relativistic phases evolve. At each storage duration, the eight configurations should be interleaved to reduce the influence of slow experimental drifts. Imperfect switching, configuration-dependent losses or phases, detector nonlinearities and unwanted multiphoton contributions must be characterized, as they can also produce a nonzero measured $I_{3,j}$. The standard quantum-mechanical prediction remains $I_{3,j}=0$ in the ideal experiment, irrespective of the presence of spacetime curvature.

\section{Phase bias and statistical sensitivity to curvature}
\label{app:curvaturesensitivity}

We consider the three-arm single-photon interferometer with memory positions $-d$, $0$ and $d$ and equal local proper storage durations $\tau_s$. We set the adjustable arm phases to $(\varphi_0,\varphi_1,\varphi_2)=(0,\beta,0)$, where $\beta$ is applied equally to both frequency components in the central arm. 
Using Eq.~\eqref{eq:Deltadifference} together with $\Delta_{01}+\Delta_{12}=\Delta_{02}$, we can re-express the inverse redshift differences as
\begin{equation}
    \Delta_{01}=\frac{\Delta_{02}-d^2\mathcal C_d}{2},
    \qquad
    \Delta_{12}=\frac{\Delta_{02}+d^2\mathcal C_d}{2}.
\end{equation}
Substituting this into Eq.~\eqref{eq:carrierenvelope} gives
\begin{equation}
    \begin{aligned} 
    P_j=\frac13+\frac29\big[&
\cos(\Phi-\Psi)\cos(\theta_j+\beta-\zeta)\\
+{}&\cos(\Phi+\Psi)\cos(\theta_j-\beta+\zeta)\\
+{}&\cos(2\Phi)\cos(2\theta_j)\big].
\end{aligned}
\end{equation}
where we have introduced the carrier phases
\begin{equation}
\theta_j=
    \frac{\bar\Omega\tau_s}{2}\Delta_{02} -\frac{2\pi j}{3}, \qquad
    \zeta= \frac{\bar\Omega\tau_s}{2}d^2\mathcal C_d,
\end{equation}
and the envelope phases
\begin{equation}
    \Phi=\frac{\omega_c\tau_s}{4}\Delta_{02}, \qquad
    \Psi=\frac{\omega_c\tau_s}{4}d^2\mathcal C_d.
\end{equation}
The envelope phases associated with the neighboring memory pairs are $\Phi_{01}^{(\mathrm{env})}=\Phi-\Psi$ and $\Phi_{12}^{(\mathrm{env})}=\Phi+\Psi$. Consequently, $2\Psi$ is the difference between the two neighboring envelope phases considered in Sec.~\ref{sec:earth}.

We can rewrite the above expression for $P_j$ as
\begin{equation}
    \begin{aligned} 
    P_j={}&\frac13+\frac29\cos(2\Phi)\cos(2\theta_j)\\
        &+\frac49\cos\Phi\cos\Psi \cos\theta_j\cos(\beta-\zeta)\\
        &-\frac49\sin\Phi\sin\Psi \sin\theta_j\sin(\beta-\zeta).
\end{aligned}
\end{equation}
At fixed $\Delta_{02}$, their derivatives with respect to $\mathcal C_d$ evaluated at $\mathcal C_d=0$ are
\begin{equation}
    \begin{aligned}
        P_j'(0) := \left.\frac{\partial P_j}{\partial\mathcal C_d} \right|_{\mathcal C_d=0} ={}&\frac{2\tau_sd^2}{9}\sin\beta\\
    &\times\left[ \bar\Omega\cos\Phi\cos\theta_j -\frac{\omega_c}{2}\sin\Phi\sin\theta_j \right].
\end{aligned}
\label{eq:curvsensslope}
\end{equation}
For $\beta=0$, the probabilities are even functions of $\mathcal C_d$, and the first-order curvature contributions cancel. For $\beta=\pi/2$, the probability changes relative to $\mathcal C_d=0$ are odd functions of $\mathcal C_d$. This phase setting maximizes the magnitude of the slope in Eq.~\eqref{eq:curvsensslope} and allows the sign of a sufficiently small curvature contribution to be resolved.

We quantify the statistical sensitivity assuming shot-noise-limited detection, with $\Delta_{02}$ and the control and propagation phases calibrated. Losses are assumed to be independent of the arm and frequency bin. The classical Fisher information per detected photon is
\begin{equation}
\mathcal{F}_{\mathcal C_d}=\sum_{j=0}^{2}\frac{1}{P_j}\left(\frac{\partial P_j}{\partial \mathcal C_d}\right)^2.
\label{eq:curvfisher}
\end{equation}
For $M$ independently detected photons and a locally unbiased estimator $\hat{\mathcal{C}}_d$, the Cram\'er--Rao bound gives $\mathrm{Var}(\hat{\mathcal{C}}_d)\geq 1/(M\mathcal{F}_{\mathcal C_d})$ at regular operating points. At $\mathcal C_d=0$, the Fisher information vanishes for $\beta=0$ when the reference probabilities are nonzero, whereas $\beta=\pi/2$ generally yields a finite value. 

For sufficiently small curvature, we can expand the output probabilities as
\begin{equation}
        P_j(\mathcal C_d) = P_j(0) +\mathcal C_d P_j'(0) +\mathcal O(\mathcal C_d^2),
\end{equation}
Let $N_j$ denote the number of photons detected at output port $j$. For $M$ independently detected photons, the counts follow a multinomial distribution with $\sum_jN_j=M$, expectation values $\langle N_j\rangle=MP_j$ and covariances
\begin{equation}
    \begin{aligned}
        \operatorname{Cov}(N_j,N_k) &= \langle N_jN_k\rangle
-\langle N_j\rangle\langle N_k\rangle \\
 &= M(P_j\delta_{jk}-P_jP_k).
    \end{aligned}
\end{equation}
Provided that $P_j(0)>0$ for all output ports and $\mathcal F_0>0$, we can construct the estimator
\begin{equation} 
    \hat{\mathcal C}_d = \frac{1}{M\mathcal F_0} \sum_{j=0}^2 \frac{P_j'(0)}{P_j(0)} N_j,
\end{equation}
where $\mathcal F_0= \left.\mathcal F_{\mathcal C_d}\right|_{\mathcal C_d=0}$. Since $\sum_jP_j$ is a constant, $\sum_jP_j'(0)=0$ and the expectation value of the estimator is
\begin{equation}
    \begin{aligned}
        \langle\hat{\mathcal C}_d\rangle =\frac{1}{\mathcal F_0}
    \sum_{j=0}^2\frac{P_j'(0)}{P_j(0)}P_j(\mathcal C_d) =\mathcal C_d+\mathcal O(\mathcal C_d^2).
    \end{aligned}
\end{equation}
The estimator is therefore locally unbiased at $\mathcal C_d=0$. For its variance, we obtain
\begin{equation}
\begin{aligned}
\operatorname{Var}_0(\hat{\mathcal C}_d)
&=\frac{1}{M^2\mathcal F_0^2}
\sum_{j,k}
\frac{P_j'(0)P_k'(0)}{P_j(0)P_k(0)}
\operatorname{Cov}(N_j,N_k) \\
&=\frac{1}{M\mathcal F_0^2}
\left[
\sum_j\frac{(P_j'(0))^2}{P_j(0)}
-\sum_{j,k}P_j'(0)P_k'(0)
\right]\\
&=\frac{1}{M\mathcal F_0^2}
\left[
\mathcal F_0-\left(\sum_jP_j'(0)\right)^2
\right] = \frac{1}{M\mathcal F_0} ,
\end{aligned}
\end{equation}
where we used again $\sum_jP_j'(0)=0$. We conclude that the estimator saturates the classical Cramér–Rao bound at the reference point, provided that $\mathcal F_0>0$ and all reference probabilities are positive. For sufficiently small curvature and a non-vanishing Fisher information, the squared signal-to-noise ratio (SNR) of the estimator follows as
\begin{equation}
        \begin{aligned}
        \mathrm{SNR}^2 &=\frac{\left(\langle\hat{\mathcal C}_d\rangle_{\mathcal C_d}
        -\langle\hat{\mathcal C}_d\rangle_0 \right)^2} {\operatorname{Var}_0(\hat{\mathcal C}_d)}\simeq M\mathcal C_d^2\mathcal F_0.
\end{aligned}
\label{eq:signaltonoise}
\end{equation}

\begin{table}[t]
\vspace{5mm}
\begin{ruledtabular}
\begin{tabular}{cccc}
$(H,\tau_s)$ & $\max_j|\Delta P_j^{(\chi)}|$ & $M_1$ \\
$(100~\mathrm{m},1~\mathrm{s})$ &  $1.8\times10^{-5}$ & $\sim 5\times10^{8}$ \\
$(1~\mathrm{km},10~\mathrm{s})$ &  $1.9\times10^{-2}$ & $\sim 7\times10^{2}$ \\
\end{tabular}
\end{ruledtabular}
\caption{Curvature-induced probability changes and numbers $M_1$ of detected photons corresponding to $\mathrm{SNR}=1$ in Eq.~\eqref{eq:signaltonoise}, evaluated at Earth's curvature using Eq.~\eqref{eq:kappachiEarth} and $\beta=\pi/2$. The wavelengths are 780~nm and 606~nm for $H=100$~m, and 1550~nm and 580~nm for $H=1$~km. Both the reference and curved profiles are evaluated at the listed storage duration and arm phase.}
\label{tab:curvsensitivity}
\end{table}

Within the quadratic approximation of the inverse redshift factor in Eq.~\eqref{eq:redshiftexpansion}, we have $\Delta_{02}=2\kappa d$ and $\mathcal C_d=\chi$, such that the sensitivity to the second spatial difference coincides with the sensitivity to the curvature parameter $\chi$. Table~\ref{tab:curvsensitivity} gives values for the maximal curvature-induced probability change $|\Delta P_j^{(\chi)}|=|P_j(\chi)-P_j(0)|$ and the necessary number of photon to reach unity SNR for the phase setting $\beta=\pi/2$ for the near-Earth parameters of Sec.~\ref{sec:earth}.

\bibliographystyle{apsrev4-2}
\bibliography{refs}
\end{document}